%% file: main.tex
\documentclass[%
 amsmath,amssymb,
 aps,
 pre,
]{revtex4}
\usepackage{graphicx}% Include figure files
\usepackage{bm}% bold math
\usepackage{xspace}
\usepackage{amsthm}
\usepackage{amsmath}
\usepackage{hyperref}
\makeatletter
\newcounter{algorithm}
\def\fps@algorithm{tbp}\def\ftype@algorithm{8}\def\ext@algorithm{loa}
\def\fnum@algorithm{Algorithm~\thealgorithm}
\newenvironment{algorithm}{\@float{algorithm}}{\end@float}
\makeatother
\usepackage{algpseudocode}
\usepackage[most]{tcolorbox}
\tcbset{algbox/.style={
  colback=gray!8, colframe=gray!45,
  boxrule=0.5pt, arc=2pt,
  left=6pt, right=6pt, top=4pt, bottom=4pt}}
\usepackage{etoolbox}
\BeforeBeginEnvironment{algorithmic}{\begin{tcolorbox}[algbox]}
\AfterEndEnvironment{algorithmic}{\end{tcolorbox}}

\newcommand{\qq}{\bm{q}}                          % state vector
\newcommand{\vv}{\bm{u}}                          % velocity
\newcommand{\BB}{\bm{B}}                          % magnetic field
\newcommand{\norm}[1]{\lVert #1\rVert}

\newcommand{\avg}[1]{\langle #1\rangle}
\newcommand{\dsgs}{DynSGS\xspace}

\theoremstyle{remark}
\newtheorem{remark}{Remark}

\begin{document}

%\preprint{APS/123-QED}

\title{Shock Capturing for Magnetogasdynamics and High-Order Continuous Spectral Elements}

\author{Simone Marras}
 \email{smarras@njit.edu}
\affiliation{%
 Department of Mechanical \& Industrial Engineering\\Department of Mathematical Sciences\\New Jersey Institute of Technology, Newark, New Jersey 07102, USA
}%

\date{\today}

\include{abstract}

\maketitle
\tableofcontents

\input{body}

%%=============================================================================
\bibliography{dynsgs_mhd}% Produces the bibliography via BibTeX (apsrev4-2 style, set by the pre option).
%%=============================================================================

\end{document}

%% file: abstract.tex
\begin{abstract}
A residual-based shock capturing model is applied to the high-order continuous spectral element (CGSEM) solution to the ideal magnetogasdynamics (MGD) equations embedded with Generalized Lagrange Multiplier (GLM) divergence cleaning.
The dissipative intensity of the shock capturing depends on the equations' residual and is agnostic to the specificity of the numerical method, hence making it an option beyond the CGSEM approach described in this paper. A natural first extension is to DGSEM, as DGSEM is becoming more and more popular for MGD simulations.
The model is tested against a suite of standard MGD benchmarks solved with elements of up to order 7 and is shown to be robust across problems of increasing difficulty, up to Mach 800. Despite the simplicity of its implementation, the proposed shock capturing model (\dsgs) is demonstrated to be robust across Mach regimes and spectral polynomial orders.
The problems it is tested against are: 1) the smooth Alfv\'en wave, 2) the Brio-Wu magnetic shock tube, 3) the Orszag-Tang vortex, 4) the rotor and 5) blast problems, 6) the density-cloud--magnetosonic-shock interaction, 7) the astrophysical jet at Mach 800, and 8) the two-dimensional magnetic flux emergence in the solar atmosphere.
While it is a common misconception that high-order continuous spectral elements cannot solve problems with shocks and only discontinuous Galerkin can, the results shown in this paper demonstrate that CGSEM is up to the task as long as it is equipped with a proper shock-capturing scheme and, where necessary, a limiter for positivity preservation. The misconception does not do justice to the advantageous computational properties of continuous spectral elements.
\end{abstract}

%% file: body.tex
%ADD citation to Sapphire++ Florian Schulze
\section{Introduction}
The numerical treatment of the magnetogasdynamics (MGD) equations presents two known problems: 1) the accurate and robust treatment of shocks and 2) the preservation of positive density and pressure \cite{boris1973flux, harten1997high, sekhar2010riemann}. In this paper, we address the first problem by proposing a shock capturing model that has proven to be robust for high-order spectral elements in non-magnetized fluid dynamics at low Mach numbers \cite{reddy2026comparison, marrasEtAl2017residual, marras2015dynsgs}. With respect to the second problem, rather than investigating novel positivity-preserving schemes for continuous spectral elements, in this study we will use a known limiter for pressure and density to prevent a simulation blow-up \cite{zhang2010positivity}. Work on positivity is out of the scope of this paper.

The MGD equations are non-linear and hyperbolic; like for the non-magnetic Euler equations, smooth initial conditions may lead to the formation of non-smooth solutions with shocks \cite{lax1954weak, leveque2002finite}. To preserve numerical stability and remove the spurious oscillations in the proximity of these shocks, several techniques have been designed and solidified for years starting from the work of Lax in the 1950s \cite{lax1954weak} and others \cite{harten1976finite, harten1987uniformly, shizgal2003towards, gardiner2005unsplit, tadmor2007filters, pirozzoli2011numerical}. With finite difference and finite volume discretizations, if pure Godunov schemes are utilized, globally dissipative discretizations may arise \cite{serna2009characteristic, li2005hllc, jiang1999high}; while advantageous for numerical stability, fine features may be damped beyond acceptable in these cases. Shock capturing models such as ENO and WENO schemes were designed to add dissipation only where necessary \cite{harten1997uniformly, shu2009high, qiu2004hermite}, some of which were recently compared for MGD by Son et al. \cite{son2025comparative}. For relativistic MGD with shocks we refer to, e.g., Del Zanna et al. \cite{del2003efficient} (Only non-relativistic MGD is considered in this paper.)

The discontinuous Galerkin (DG) code \textit{SpECTRE} \cite{kidder2017spectre} has been extensively used in astrophysics. For example, Deppe et al. \cite{deppe2022simulating} used it to assess the effectiveness of different limiting strategies to simulate idealized neutron stars, finding that a hybrid DG-finite-difference approach is the most robust among those tested. In the case of piecewise linear finite elements for MGD, Kuzmin and Klyushnev \cite{kuzmin2020limiting} use an FCT approach to fulfill the local maximum principle and preserve the positivity of the density and thermodynamic pressure in idealized simulations. An approach to preserve positivity and to regularize the inviscid MGD solution was recently proposed by Dao et al. with a viscous regularization of the MHD equations \cite{dao2024viscous} and a novel structure-preserving discretization of a non-flux based MGD system \cite{dao2024structure} which, however, is only second-order accurate for smooth problems. 
An entropy stable model was proposed by Winters and Gassner \cite{winters2016affordable} and Derigs et al. \cite{derigs2016novel}. Ranocha et al. \cite{ranocha2020discrete} used summation-by-parts, while Babbar and Ranocha \cite{babbar2026compact} analyzed the properties of a compact Runge-Kutta flux reconstruction method for non-conservative MGD systems using the DG code Trixi.jl \cite{ranocha2021adaptive, schlottke2021purely}. 

Continuous Galerkin SEM is much less common than finite volumes and DG for compressible fluid dynamics and MGD because, from a purely mathematical analysis perspective, discontinuous solutions do not live in the space of admissible bases for continuous elements. This being said, continuous finite and spectral elements have been successfully adopted for compressible fluid dynamics for decades (see, e.g. \cite{zienkiewiczCodina1995, zienkiewiczMorgan1995, lomtev1998spectral, guermond2011entropy}) as long as proper artificial dissipation is used to handle the numerical noise in the shocks proximity.
In the specific case of astrophysical simulations, finite difference and pseudo spectral methods are a standard approach to solving star dynamics; but to simulate solar oscillations with realistic rotation and stratification, these standard approaches are not necessarily optimal and often lead to imprecise physical results (Refer to the very recent paper by Pham et al. \cite{pham2026numerical} for details). Finite volumes and element-based Galerkin methods are percolating as the new standard in astrophysics today as they did about two decades ago in the field of numerical weather prediction \cite{marrasEtAl2015review}.
%It is a common misconception that high-order continuous SEM cannot resolve problems with shocks and only discontinuous Galerkin can, despite the fact that classical continuous finite elements have been used for compressible fluid dynamics for decades (see, e.g. \cite{zienkiewiczCodina1995}). The results shown in this paper demonstrate the opposite across Mach numbers. The misconception does not do justice to the advantageous computational properties of continuous spectral elements.
When used, CG-SEM requires a numerical mechanism to preserve stability, and some type of adaptive diffusion to capture and stabilize large gradients without overly dissipating them.
The option that we propose in this paper builds the viscosity coefficient as in Dao and Nazarov's residual-based method for linear finite elements in MGD \cite{dao2022high}, but applies it to high-order spectral elements in the monolithic parabolic form described by Guermond and Popov \cite{guermondPopov2014} and Dao and Nazarov \cite{dao2022monolithic}; i.e. the same viscosity acts on every conserved variable.
This method was originally proposed for classical gas dynamics with shock waves by Nazarov and Hoffman in \cite{nazarov2013residual} and later extended by Marras et al. \cite{marras2015dynsgs} to stabilize the SEM solution to the Euler equations of very-low Mach number stratified flows for atmospheric modeling. The method was named DynSGS in those papers, and its abbreviation DSGS is used throughout this article. Because the diffusion of DSGS is based on the residual of the governing equations, for an exact solution the diffusion vanishes exactly; for a discrete solution it is small where the solution is resolved, and it increases (even by orders of magnitude) where it is not resolved. The model has been shown to be robust across different Mach numbers and for continuous and discontinuous Galerkin alike. It is so easy to implement that it was used to capture sharp shallow water fronts with DG \cite{marras2015sw}, to preserve the shape and amplitude of linear and non-linear ultrasound waves \cite{kelly2018linear, kelly2017nonlinear}, and compared against its own different implementation flavors in \cite{reddy2026comparison}. It is similar in nature to Guermond's entropy-viscosity method \cite{guermond2011entropy} whereby the entropy residual is used instead of the residual of the governing equations to build the diffusion.
The model is only a function of the residual of the governing equations but has no constraints on the underlying numerical discretization. For this reason, the interested users may implement it into their own numerical model regardless of its spatial discretization. 

The shock capturing at hand removes oscillations in the proximity of shocks where pressure may become negative, but it does not guarantee positivity across the domain because a residual-based diffusion does not fulfill the maximum principle. To preserve positivity, a continuous Galerkin variation of Zhang and Shu's limiter is used \cite{zhang2010positivity}. Future work will implement a continuous Galerkin analogue of Derigs et al.'s entropy stable approach designed to guarantee pressure positivity \cite{derigs2016novel} with DG.
It is common understanding that ML/AI is quickly enabling fast inference of physical phenomena as long as there is a sufficient amount of data available to learn from. While it has been shown that ML is capable of modeling the  Earth atmospheric dynamics thanks to decades of continuous reanalysis of global measurements (ERA5 global reanalysis \cite{era5global}), the same is seldom true in astrophysics, where the collection of data requires costly hardware, years or decades of measurement campaigns and, most of all, data is comparatively scarce. 
When available, data from solar observation are often remote sensing as 2D or line-of-sight projections; many of these observations, including indirect 3D measurements of convective motion in the interior, may not resolve the scales at which shocks and reconnection operate (see, e.g., \cite{casini2017magnetic, wiegelmann2021force} on the possible limits of solar measurements).

Even for the Sun, the best-observed star due to its proximity to the Earth, some critical quantities stay unobservable. For these reasons, numerical simulations remain a fundamental tool for scientific discovery of outer space star dynamics.

The governing equations and tests were implemented inside release 1.2.0 of Jexpresso.jl \cite{jexpresso, marras2025jexpresso}.

%%=============================================================================
\section{Governing equations}
%%=============================================================================
\subsection{Ideal, generalized-Lagrange-multiplier MGD equations}
The 2.5D non-viscous MGD equations in conservative form solved in this study are described below. While all tests are defined in a 2D domain, the nature of the magnetic field involves an out-of-plane contribution to the governing equations, hence the $2.5$ dimensions. 
The general system of conservation laws for the solution vector 

\begin{equation}
  \qq = \big[\rho,\ \rho u,\ \rho v,\ \rho w, \ E, \ B_x,\ B_y, \ B_z, \ \psi]^{T}
  \label{eq:qvars}
\end{equation}

takes the standard form 

\begin{equation}
\label{eq:conslaw}
\frac{\partial \boldsymbol{q}}{\partial t} + \nabla\cdot\boldsymbol{F} = \boldsymbol{S},
\qquad 
\end{equation}
where $\boldsymbol{F}=(\boldsymbol{F}_1,\dots,\boldsymbol{F}_d)$ collects the non-viscous fluxes in each direction $k=1\dots d$, with $d$ the number of space dimensions. The operator $\nabla\cdot\boldsymbol{F}=\sum_{k=1}^{d}\partial\boldsymbol{F}_k/\partial x_k$ is applied to each equation, and $\textbf{S}(\qq)$ is the source vector.
The components of $\qq$ are the fluid density $\rho$, the velocity components $(u,v,w)$, the total energy $E$, the magnetic field components $B_x$, $B_y$, $B_z$, and $\psi$, the \textit{generalized Lagrange multiplier} (GLM) divergence-cleaning field. The system lives in the space-time domain $\Omega \times t$. 
In two dimensions the fluxes and source are

\begin{equation}
  \boldsymbol{F}_1 =
  \begin{bmatrix}
    \rho u \\
    \rho u^2 + p + \tfrac{1}{2}\|\boldsymbol{B}\|^2 - B_x^2 \\
    \rho v u - B_x B_y \\
    \rho w u - B_x B_z \\
    {\mathcal H} u
      - B_x\,(\boldsymbol{u}\cdot\boldsymbol{B}) + c_h\,\psi\,B_x \\
    c_h\,\psi \\
    u B_y - v B_x \\
    u B_z - w B_x \\
    c_h\,B_x
  \end{bmatrix},
  \quad
  \boldsymbol{F}_2 =
  \begin{bmatrix}
    \rho v \\
    \rho u v - B_y B_x \\
    \rho v^2 + p + \tfrac{1}{2}\|\boldsymbol{B}\|^2 - B_y^2 \\
    \rho w v - B_y B_z \\
    {\mathcal H} v
      - B_y\,(\boldsymbol{u}\cdot\boldsymbol{B}) + c_h\,\psi\,B_y \\
    v B_x - u B_y \\
    c_h\,\psi \\
    v B_z - w B_y \\
    c_h\,B_y
  \end{bmatrix},
  \quad
  \boldsymbol{S} =
    \begin{bmatrix}
  0 \\ 
  0 \\ 
  0 \\
  0 \\
  0 \\
  0 \\ 
  0 \\
  0 \\
  -\dfrac{c_h}{c_r}\,\psi
\end{bmatrix},
\label{eq:mhd}
\end{equation}
where $S$ contains only the Dedner damping $-(c_h/c_r)\psi$ of the GLM field with $c_r = 0.18$. $c_h$ is the propagation speed of the divergence error and is calculated at the end of this section after defining the characteristic fast and slow speeds $c_{f,s}$.

The thermodynamic pressure is diagnosed with the equation of state for ideal magnetized fluids:
\begin{equation}
\label{eq:pressure}
  p = (\gamma - 1)\left(E
    - \tfrac{1}{2}\rho\|\boldsymbol{u}\|^2
    - \tfrac{1}{2}\|\boldsymbol{B}\|^2
    - \tfrac{1}{2}\psi^2\right),
  \qquad
\end{equation}
where $\gamma$ is the ratio of specific heats (the values are defined problem-by-problem) and the enthalpy ${\mathcal H}$ in the energy flux of \eqref{eq:mhd} is
\begin{equation}
{\mathcal H} = E - \frac{1}{2}\psi^2 + p + \tfrac{1}{2}\|\boldsymbol{B}\|^2.
\end{equation}
In ${\mathcal H}$, $p + \|\boldsymbol{B}\|^2/2$ is the total pressure and $E - \frac{1}{2}\psi^2$ is the energy transported by the flow; because $\psi$ is not advected, its energy is excluded. Moreover, while the total energy is conserved, the $\psi^2/2$ dissipated by the damping term in \eqref{eq:mhd} becomes heat, contributing to the internal energy \cite{derigs2018ideal}.
The GLM-MHD system above has nine characteristic waves whose propagation speeds $\{u_n,\; u_n \pm c_a,\; u_n \pm c_s,\; u_n \pm c_f,\; \pm c_h\}$, with $u_n = \mathbf{u}\cdot\mathbf{n}$, are function of the fast (plus sign in the formula below) and slow (minus sign) speeds 

\begin{equation}
  c_{f,s} = \left[
    \frac{\gamma p + \|\boldsymbol{B}\|^2
          \pm \sqrt{\left(\gamma p + \|\boldsymbol{B}\|^2\right)^2 - 4\gamma p B_n^2}}
         {2\rho}
  \right]^{1/2}.
  \label{eq:cfs}
\end{equation}

The coupling of $B$ and $\psi$ leads to a propagation speed $c_h$ of the divergence error; its maximum value is defined once at the initial condition step and kept constant throughout the run:

\begin{equation}
\label{eq:ch}
  c_h = \max_{\Omega}\left( \|\boldsymbol{u}\| + \hat{c}_f \right)\Big|_{t=0},
\end{equation}
whose largest value is bounded by the fastest speed of propagation of the characteristic waves 
\begin{equation}
  \hat{c}_f = \sqrt{\frac{\gamma p + \|\boldsymbol{B}\|^2}{\rho}}
  \;\ge\; c_f.
  \label{eq:ch}
\end{equation}

\subsection{Magnetic-divergence cleaning}
As pointed out by Derigs et al. \cite{derigs2018ideal} by physical considerations, and previously discussed by Godunov \cite{godunov1972symmetric} and Powell et al. \cite{powell1999solution} among others, the idealized  magnetized compressible equations in conservation form are only valid if $\nabla\cdot{\bf B}=0$ (see also \cite{toth2000b, brackbill1980effect}); should this not be fulfilled numerically--also referred to as compatibility condition or mimetic property \cite{cottershipton12}--a divergence-diminishing technique should be embedded in the numerical approximation to control the numerical error (see, e.g., \cite{balsara1999staggered}). What Derigs et al. did was to design a numerical scheme that is divergence-diminishing by construction that resulted in almost machine-precision reduction of the integrated absolute magnetic field divergence. 
To enforce $\nabla\cdot{\bf B}=0$, Dedner et al. \cite{dedner2002hyperbolic} leveraged the idea of generalized Lagrange multiplier (GLM) by Munz et al. \cite{munz2000divergence}. This approach is used in this paper.  This method requires the transport of an auxiliary scalar, $\psi$, and there are a few options to handle it. Among those described by Dao and Nazarov \cite{dao2022high}, the hyperbolic-parabolic correction approach was selected for our study because its implementation is seamless for our software infrastructure based on conservation laws with fluxes and sources. It was also shown to be sufficiently effective compared to the other approaches although, arguably, not the best of all (see Fig. 5 of \cite{dao2022high}).
It is worth referring to Appendix A of Wu and Shu \cite{wu2018provably} who give a non-rigorous proof that negative pressure may appear also in the exact solution to the conservative MHD equations if $\nabla\cdot \mathbf{B}\neq0$.

%%=============================================================================
\section{Space and time approximations}
%%=============================================================================
The governing equations are approximated by continuous spectral elements (CG-SEM) of order $p$ in space with explicit time stepping using Carpenter and Kennedy's five-stage, fourth-order low-storage Runge-Kutta solver \cite{carpenter1994fourth} due to its large stability region.
The domain $\Omega$ is partitioned into $N_e$ non-overlapping elements $\Omega_e$. In multiple dimensions, on each element the solution is expanded in a tensor product of Lagrange polynomials of degree $p$ whose $N=p+1$ zeros are the Legendre--Gauss--Lobatto (LGL) nodes. The same LGL nodes are used as both the interpolation and quadrature points. The solution continuity across neighboring elements is imposed by direct stiffness summation (DSS, also referred to as assembly in the finite element literature). 

The semi-discrete system in compact form is 

\begin{equation}
   \boldsymbol{M}\,\frac{d\qq^h}{dt} = \boldsymbol{RHS}(\qq^h),
\label{eq:SEM}
\end{equation}
where $\boldsymbol{M}$ is the naturally diagonal mass matrix and $\boldsymbol{RHS}$ the SEM-discretized right-hand side

\begin{equation}
  \boldsymbol{RHS} = \bigoplus_{e}\left[
    -\int_{\Omega_e} \sum_{k=1}^{d} \frac{\partial \phi}{\partial x_k}\,\boldsymbol{F}_k \, d\Omega
    \;+\; \oint_{\partial\Omega_e} \phi \sum_{k=1}^{d} n_k\, \boldsymbol{F}_k \, d\Gamma
    \;+\; \int_{\Omega_e} \phi\, \boldsymbol{S}\, d\Omega
  \right] \in \mathbb{R}^{neq\times npoin}.
\end{equation}
The $\bigoplus_e$ denotes the direct-stiffness summation and the boundary integral cancels across neighboring elements on the interior of the domain. Time integration uses the low-storage five-stage fourth-order Runge--Kutta scheme of Carpenter and Kennedy \cite{carpenter1994fourth} for all tests shown in this paper.
An inexact quadrature rule is used to calculate the integrals where tensor-product bases are built on tensor-product grids on quadrilateral elements. This approach--standard to build high-order spectral elements--leads to an extremely fast algorithm by means of Orszag's partial summation. The details are left to, e.g., \cite{boydBook, giraldoBOOK, devilleFischerMundBOOK}.

%%=============================================================================
\section{The shock capturing model and its relationship with high-order SEM}
\label{sec:dsgs}
%%=============================================================================
\subsection{Residual-based viscosity}
The shock capturing viscosity term used for this study is a function of the equation's residual defined on node $i$ simply as:

\begin{equation}
  \boldsymbol{Res}(\qq_i^h) \;=\; \frac{\partial \qq^h_i}{\partial t} - \boldsymbol{M}_e^{-1}\boldsymbol{RHS}(\qq^h_i).
  \label{eq:residual-continuous}
\end{equation}

\begin{remark}[Clarification on the notation $\boldsymbol{Res}(\qq_i^h)$] The residual is a vector (bold) of length $neqs$ evaluated at every solution point \textit{i}.
\end{remark}
The residual is a measure of the local truncation error. For this reason, when the solution is exact (the time derivative and the right-hand side are exactly identical), then $\boldsymbol{Res}_i \equiv 0$. However, this is only realistically achievable where the discrete solution is smooth and there are no gradients because it is in the discrete gradients where the truncation error lives. This is when the residual-dependent diffusion kicks in with an intensity that is as large as the error dictates. The value of $\partial \qq_i/\partial t$ is not available to the Carpenter-Kennedy stages. Based on the standard approach proposed in \cite{nazarov2013residual}, it is approximated by the BDF2 difference

\begin{equation}
  \frac{\partial \qq_i}{\partial t}\Big|^{\,n}
  \;\approx\;
  \frac{3\qq_i^{\,n} - 4\qq_i^{\,n-1} + \qq_i^{\,n-2}}{2\Delta t}.
  \label{eq:bdf2}
\end{equation}

The discrete residual at time-level $n$ then  becomes:

\begin{equation}
  \boldsymbol{Res}_i^{\,n} \;=\;
  \frac{3\qq_{i}^{\,n} - 4\qq_{i}^{\,n-1} + \qq_{i}^{\,n-2}}{2\Delta t}
  \;-\; \big(\boldsymbol{M}_e^{-1}\boldsymbol{RHS}_i\big).
  \label{eq:residual-discrete}
\end{equation}

\begin{remark}[Residual evaluation in time]
\label{rem:cadence}
The two previous time levels $\qq^{n-1}, \qq^{n-2}$ in \eqref{eq:residual-discrete} are stored at the end of each full time step regardless of the number of stages of the time-integrator.
\end{remark}

The \dsgs\ viscosity is built per element $\Omega_e$ and capped by a wave-speed bound in the following way:

\begin{align}
\mu_{\rm Res}\big|_e &= C_1\,\Delta_e^2\,\max\big(0,\ r_e-c\big),
\qquad r_e=\max_{i\in\mathcal I}\ \frac{\|\boldsymbol{Res}_i\|_{\infty,\Omega_e}}{\max\!\big(\|\qq_i-\langle \qq_i\rangle\|_{\infty,\Omega_e},\ \sigma_i\big)+\epsilon},\label{eq:mures}\\
\mu_{\max}\big|_e &= C_2\,\Delta_e\,\| |\boldsymbol u|+c_f\|_{\infty,\Omega_e},\label{eq:mumax}\\
\mu_c\big|_e &= \min\big(\mu_{\rm Res}\big|_e,\ \mu_{\max}\big|_e\big),\label{eq:muc}\\
% \mu_c\big|_e &= \max\!\Big(0,\ \min\big(\mu_{\rm Res}\big|_e,\ \mu_{\max}\big|_e\big)\Big),\label{eq:muc}\\
%
\mu\big|_e &= \max\!\Big(\mu_c\big|_e,\ C_{\min}\,\Delta_e\,\| |\boldsymbol u|+c_f\|_{\infty,\Omega_e}\Big).\label{eq:mu}
\end{align}
where $\Delta_e=h_e/N$ is the average distance between two neighboring nodes inside an element $e$ whose length $h_e$ is the shortest side of $\Omega_e$ along the coordinate axes; constant $c$ is the cutoff constant specified in Table~\ref{tab:dsgs_sigma_c} for each problem. The nominal values of the constants $C_1$ and $C_2$ are, respectively, 1 and 0.5 \cite{nazarov2013residual, marras2015dynsgs} for all cases unless otherwise stated. The value of $C_{\rm min}$ is zero for all the problems described in this paper except for two of them as specified in Table~\ref{tab:dsgs_sigma_c}. Notice that it is required that $C_{\rm min}<C_2$.

The normalization in the definition of $r_e$ is taken over each element $\Omega_e$. We hence define $\langle \qq_i\rangle$ as the mean of $\qq_i$ over $\Omega_e$. The constant $\epsilon=10^{-16}$ is necessary to prevent division by zero.
The max runs over the equations
\[
\mathcal I_{\rm eq}=\{\rho,\ \rho u,\ \rho v,\ \rho w,\ B_x,\ B_y,\ B_z\}.
\]

Where indicated, the set is extended to $\mathcal I_{\rm eq}\cup\{\rho e\}$, where $e$ is the internal energy whose residual is
\[
\boldsymbol{Res}_{\rho e}\equiv\sum_{ieq}\frac{\partial(\rho e)}{\partial \qq_{ieq}}\,\boldsymbol{Res}_{ieq}
=\boldsymbol{Res}_{\rho e}+\tfrac12|\boldsymbol u|^2 \boldsymbol{Res}_\rho-\boldsymbol u\cdot \boldsymbol{Res}_{\rho\boldsymbol u}-\boldsymbol B\cdot \boldsymbol{Res}_{\boldsymbol B}-\psi \boldsymbol{Res}_\psi,
~~~{\rm where}~~~
\rho e=E-\frac{|\rho\boldsymbol u|^2}{2\rho}-\tfrac12|\boldsymbol B|^2-\tfrac12\psi^2 .
\]
This residual is always normalized over $\Omega_e$. The cleaning parameter $\psi$ should never affect (or be affected by) the \dsgs\ viscosity.
When we set $C_{\min}=0$, $\mu|_e=\mu_c|_e$ is recovered.

All means are computed per-element $\Omega_e$ and are indicated with $\langle\rho\rangle,  \langle\rho\boldsymbol u\rangle, \langle E\rangle, \langle\boldsymbol B\rangle$. The pressure of this mean state (not the mean of the pressure) is
\[
p_\star=(\gamma-1)\max\!\Big(\langle E\rangle-\tfrac12\,\frac{|\langle\rho\boldsymbol u\rangle|^2}{\langle\rho\rangle}-\tfrac12\,|\langle\boldsymbol B\rangle|^2,\ 0\Big).
\]
Unlike Eq.~\eqref{eq:pressure}, $\psi$ is not included here because $p_\star$ is only used to set the scale of the floors.
From it we build a reference speed $c_{a\star}$, which is either the sound speed or the fast-speed bound:
\[
c_{a\star}=\sqrt{\gamma p_\star/\langle\rho\rangle}\qquad\text{or}\qquad c_{a\star}=\sqrt{(\gamma p_\star+|\langle\boldsymbol B\rangle|^2)/\langle\rho\rangle}.
\]

\subsection{Normalization floors}
\label{sec:floors}
As explained in, e.g., \cite{marras2015dynsgs}, the normalization term $\|\qq_i-\langle \qq_i\rangle_{\star}\|_{L^\infty(\Omega_e)}$ is necessary for physical consistency of the dissipation term. Nonetheless, this is identically zero for any uniform or any zero-valued flow. For this reason, the quantity $\sigma_i$ is added to it in the definition of $r_e$ in \eqref{eq:mures} and is defined as follows for each equation residual:
\begin{equation}
\label{eq:floors}
\sigma_\rho=\langle\rho\rangle,\qquad
\sigma_{\rho u}=\sigma_{\rho v}=\sigma_{\rho w}=\langle\rho\rangle\,c_{a\star},\qquad
\sigma_E=\langle\rho\rangle\,c_{a\star}^2,\qquad
\sigma_{B_x}=\sigma_{B_y}=\sigma_{B_z}=\sqrt{\langle\rho\rangle}\,c_{a\star},
\end{equation}
\[
\sigma_{\rho e}=\gamma\,p_\star.
\]
\begin{table*}[htbp]
\caption{Per-case settings of the DynSGS normalization and viscosity in Eqs.~\eqref{eq:mures}--\eqref{eq:mu}.
$\Omega_e$ is the region over which the means $\langle\cdot\rangle$, the spread $\|\qq_i-\langle \qq_i\rangle\|_{L^\infty(\Omega_e)}$ and the floors $\sigma_i$ are computed.
$\mathcal I$ is the set of equations in the max.
$c_{a\star}$ is the reference speed in $\sigma_i$.
$c$ is the cutoff and $C_{\min}$ the background coefficient.
The floors are $\sigma_\rho=\langle\rho\rangle$, $\sigma_{\rho u}=\sigma_{\rho v}=\sigma_{\rho w}=\langle\rho\rangle c_{a\star}$, $\sigma_E=\langle\rho\rangle c_{a\star}^2$, $\sigma_{B_x}=\sigma_{B_y}=\sigma_{B_z}=\sqrt{\langle\rho\rangle}\,c_{a\star}$, and $\sigma_{\rho e}=\gamma p_\star$.
They are evaluated at the mean conserved state $\langle\rho\rangle=\langle\rho\rangle$, $\langle\rho\boldsymbol u\rangle=\langle\rho\boldsymbol u\rangle$, $\langle E\rangle=\langle E\rangle$, $\langle\boldsymbol B\rangle=\langle\boldsymbol B\rangle$.
Its pressure is
$p_\star=(\gamma-1)\max\!\big(\langle E\rangle-\tfrac12|\langle\rho\boldsymbol u\rangle|^2/\langle\rho\rangle-\tfrac12|\langle\boldsymbol B\rangle|^2,\,0\big)$, with $\psi$ excluded.}
\label{tab:dsgs_sigma_c}
\renewcommand{\arraystretch}{1.45}
\begin{ruledtabular}
\begin{tabular}{lccccc}
case & & Conserved vars & $c_{a\star}$ & $c$ & $C_{\min}$ \\
\colrule
Brio--Wu (1D)         &   & $\mathcal I_{\rm eq}$ & $\sqrt{\gamma p_\star/\langle\rho\rangle}$ & $0$ & $0.06$ \\
Orszag--Tang          &   & $\mathcal I_{\rm eq}$ & $\sqrt{\gamma p_\star/\langle\rho\rangle}$ & $0$ & $0$ \\
%Smooth vortex         &   & $\mathcal I_{\rm eq}$ & $\sqrt{\gamma p_\star/\langle\rho\rangle}$ & $10^{-3}$ & $0$ \\
Alfv\'en wave         &    & $\mathcal I_{\rm eq}$ & $\sqrt{\gamma p_\star/\langle\rho\rangle}$ & $10^{-3}$ & $0$ \\
Rotor                 & & $\mathcal I_{\rm eq}$ & $\sqrt{\gamma p_\star/\langle\rho\rangle}$ & $0$ & $0$ \\
Blast                 &  & $\mathcal I_{\rm eq}\cup\{\rho e\}$ & $\sqrt{(\gamma p_\star+|\langle\boldsymbol B\rangle|^2)/\langle\rho\rangle}$ & $0$ & $0$ \\
Shock--cloud          &  & $\mathcal I_{\rm eq}\cup\{\rho e\}$ & $\sqrt{(\gamma p_\star+|\langle\boldsymbol B\rangle|^2)/\langle\rho\rangle}$ & $0$ & $0$ \\
Astrophysical jet     &  & $\mathcal I_{\rm eq}$ & $\sqrt{(\gamma p_\star+|\langle\boldsymbol B\rangle|^2)/\langle\rho\rangle}$ & $0$ & $0$ \\
Flux emergence & & $\mathcal I_{\rm eq}$ & $\sqrt{\gamma p_\star/\langle\rho\rangle}$ & $0$ & $0.03$ \\
\end{tabular}
\end{ruledtabular}
\end{table*}

\begin{remark}[Cutoff $c$]
\label{rmk:cutoff}
Notice that the cutoff $c$ becomes only relevant for problems without shock because $r_e\gg c$ in the presence of shocks or strong pressure waves. When the wave is smooth and resolved--such as is the case of the Alfv\'en wave problem--, the residual $r_e$ is nonzero but is smaller than the cutoff $c=1e-3$, so that $\mu_{\rm Res}$ becomes exactly zero. The reason why the numerical residual is not-exactly zero for smooth waves is because of the non-zero truncation (phase) error of the BDF2 time difference used in its definition.
\end{remark}

\begin{remark}[Time step]
We observed for all of the simulations presented in this paper that the value of $\Delta t$ is not limited by the \dsgs viscosity for any of the problems described in Section \ref{sec:numTests} as long as it fulfills the inviscid CFL condition.

% Because $\mu\big|_e \le C_2\Delta_e\| |\vv|+c_f \|_{\infty, \Omega}$, the diffusive stability
% limit satisfies
% \[
%   \Delta t_{\mathrm{visc}} \sim \frac{\Delta_e^2}{\mu\big|_e}
%   \;\ge\; \frac{1}{C_2}\,\frac{\Delta_e}{\| |\vv|+c_f\|}_{\infty, \Omega}
%   \;=\; \frac{1}{C_2}\,\Delta t_{\mathrm{CFL}} .
% \]
% With $C_2 = 1/2$ the model can never impose a step restriction tighter than
% twice the hyperbolic CFL limit. This indicates that \dsgs\ does not need a separate viscous time-step control even for explicit time integration.
\end{remark}

% Following \cite{dao2022high}, a nodal first-order viscosity is computed at node $i$ as a function of the largest among the eight eigenvalues 
% \begin{equation}
% \lambda_{1,8}= {\bf u\cdot n}\pm c_f, 
% \lambda_{2,7}= ~{\bf u\cdot n}\pm c_a,
% \lambda_{3,6}= ~{\bf u\cdot n}\pm c_s,
% \lambda_{4,5}= ~{\bf u\cdot n}
% \label{eq:eigen}
% \end{equation}
% of the inviscid MGD system at time level $n$ for unit vector $\textbf{n}$. The largest eigenvalue 
% \begin{equation*}
%     \lambda_{\max} = \max_{{\rm eig}=1,\dots,8}|\lambda_{\rm eig}|
% \end{equation*}
% is a measure of the fastest propagating wave in any direction.

\begin{remark}[Note on the role of the $\psi$ equation on the DynSGS definition]
\label{sec:resset}

$\mathcal{I}$ in \eqref{eq:mures} runs over the \emph{conservation
laws} excluding the equation for $\psi$, which is an auxiliary scalar whose only purpose is to enforce the zero-divergence of the magnetic field. The $\psi$ field is not a conserved quantity, and 
its source $(c_h/c_r)\psi$ is a stiff damping factor whose magnitude
dominates its residual; for this reason, if the residual of the $\psi$ equation is included in the $\max$ operation, it would bias the viscosity required by the physical variables of the system.
This being said, $\psi$ still requires to be stabilized by means of the effective DynSGS viscosity, but it has no say on how much of it should be added to the system.
\end{remark}

\subsection{The stabilized system}
While the residuals to build the \dsgs diffusion coefficient come from the inviscid equations \eqref{eq:conslaw} with the fluxes \eqref{eq:mhd}, the solution is found for the \dsgs-regularized equations

% \begin{equation}
% \frac{\partial \mathbf{q}}{\partial t}
% + \frac{\partial \mathbf{F}_1}{\partial x} + \frac{\partial \mathbf{F}_2}{\partial y}
% = \mathbf{S}
% + \frac{\partial \mathbf{F}^v_{1}}{\partial x} + \frac{\partial \mathbf{F}^v_{2}}{\partial y},
% \qquad
% \big(F^v_{1,\mathrm{ivar}},\,F^v_{2,\mathrm{ivar}}\big)
% = \mu_{\mathrm{ivar}}|_e\,\nabla q_{\mathrm{ivar}},
% \quad \mathrm{ivar}=1,\dots,9,
% \label{eq:stabilized}
% \end{equation}

\begin{equation}
\frac{\partial \boldsymbol{q}}{\partial t} + \nabla\cdot\boldsymbol{F}
 = \nabla\cdot\boldsymbol{F}^v + \boldsymbol{S},
\qquad \boldsymbol{F}^v = \mu|_e\,\nabla\boldsymbol{q}, 
\label{eq:stabilized}
\end{equation}
where $\nabla\cdot(\mu|_e\nabla q_{\mathrm{ivar}})$ acts on all conserved variables $\mathbf{q}=(\rho,\rho u,\rho v, \rho w,E,B_x,B_y,B_z,\psi)$, including density. 
In components, $F^v_{k,\mathrm{ivar}}=\mu|_e\,\partial q_{\mathrm{ivar}}/\partial x_k$ is the diffusive flux of equation $\mathrm{ivar}$ in direction $k=1\dots d$. This form of the diffusion operator is used for all tests except for the flux emergence case described at the end of the paper, where the diffusion is applied on the perturbation from the stratified background state.

Figures~\ref{fig:rotor_conservation} and \ref{fig:blast_conservation} show the trend of mass and energy conservation, where both curves level off to a constant value after a transitory period that feels the non-conservative effect of the limiter. The divergence form of the term $\nabla\cdot(\mu|_e\nabla\rho)$ can only distribute mass within $\Omega$ and modify it through the boundary by means of mass fluxes. 
Diffusing all conserved variables with the same coefficient is the monolithic parabolic regularization by Guermond and Popov for the Euler equations \cite{guermondPopov2014}, and Dao and Nazarov for the ideal MHD equations \cite{dao2022monolithic}. This approach differs from that of \cite{dao2022high} where density is diffused by a Laplace operator but the Navier-Stokes stress, heat conduction, and resistivity are used for the other equations.

\dsgs is used for numerical regularization, not as a proxy of physical viscosity; that is why the conserved variables can be diffused without affecting conservation. To keep the regularization consistent while diffusing $\rho$, we diffuse $\rho\mathbf{u}$ and $E$ with the same coefficient rather than $\mathbf{u}$ and $T$, so that the momentum and energy viscous fluxes $\mu|_e\nabla(\rho\mathbf{u})$ and $\mu|_e\nabla E$ are consistent with the mass flux $\mu|_e\nabla\rho$ and no spurious velocity or pressure is generated across the contact discontinuities. 

Finally, the induction equation is diffused directly in
$\BB$ by means of $\nabla\cdot(\eta_e\nabla\BB)$, with $\eta_e=\mu\big|_e$ as the kinematic DynSGS
coefficient which can be interpreted as a magnetic \emph{turbulent resistivity}. It is worth pointing out that the divergence of the added term with uniform $\eta_e$ 
within an element leads to 
\begin{equation}
  \frac{\partial (\nabla\cdot\BB)}{\partial t}
  \;=\; \cdots \;+\; \eta_e\,\nabla^2(\nabla\cdot\BB),
  \label{eq:divb-diffusion}
\end{equation}
which diffuses $\nabla\cdot\BB$ in the induction equation. The two mechanisms cooperate:
GLM handles the divergence error whereas \dsgs\ diffuses it.

% Algorithm 1, rewritten for the conserved form and element (Omega_e) normalization.
% Every line and code reference checked against branch sm/MHDpaper, commit a9d4a93 (13 Dec 2026).
% SGS.jl = src/kernel/physics/SGS.jl, rhs.jl = src/kernel/operators/rhs.jl, mesh.jl = src/kernel/mesh/mesh.jl
\begin{algorithm}[h]
\caption{\dsgs\ for 2.5D ideal GLM-MHD. The calculation of \dsgs is done once per time-step at the first 
of the $s$ Runge-Kutta stages between $t^n$ and $t^{n+1}$ (stage $s$,
stage state $q^{(s)}$, $q^{(1)}=q^n$). Means, spreads and floors are taken over each element $\Omega_e$. For order-$p$ polynomials there are $N$ LGL points per element direction.
Element nodes are indexed as in the code, 1-based, $i,j,k,l = 1\dots N$: $(i,j)$ is the node where a
result is stored (tensor product bases are used). 
The notation and CG implementation follow those clearly described in the book by Giraldo \cite{giraldoBOOK}.}
\label{alg:dsgs}
\begin{algorithmic}[1]
\If{$s=1$} \Comment{first call of step $n$}                                  % rhs.jl:1223-1224
  \State $q^{n-2}\gets q^{n-1}$;\ $q^{n-1}\gets q^{n}$;\ $q^{n}\gets q^{(1)}$  % rhs.jl:1231-1233
\EndIf
\If{$s=1$ \textbf{or} $n<2$} \Comment{else: keep $\mu|_e$ of stage 1}      % rhs.jl:1244-1245,1287; SGS.jl:1752
  \If{$n<n_{\rm hold}$} \Comment{start-up hold}                              % rhs.jl:1246-1261, 238-243
    \State $(\alpha_0,\alpha_1,\alpha_2)\gets(0,0,0)$;\ \ $\mathrm{RHS}^{e}_{\rm DSGS}\gets 0$ \Comment{residual copy only; the inviscid RHS is untouched}          % rhs.jl:1261, 252-254
  \Else
    \State $(\alpha_0,\alpha_1,\alpha_2)\gets\big(\tfrac{3}{2},-2,\tfrac12\big)/\Delta t$  % rhs.jl:1272-1274
    \State $\mathrm{RHS}^{e}_{\rm DSGS}\gets\mathrm{RHS}^{e}$, the element inviscid weak RHS of $q^{(s)}$ (flux $F_1,F_2$ and source, before DSS) % rhs.jl:1156, 329
  \EndIf
  \For{each element $\Omega_e$}                                                % SGS.jl:1832
    \State $\Delta_e\gets h_e/N$,\ \ $h_e=\min(\Delta x_e,\Delta y_e)$ of its corners % SGS.jl:1835; mesh.jl:6489-6492
    \State $\avg{q_{\mathrm{ivar}}}_e\gets\frac{1}{(N)^2}\sum_{i,j=1}^{N}q^{(s)}_{\mathrm{ivar},ij}$,\ $\mathrm{ivar}=1,\dots,9$  % SGS.jl:1847-1861
    \State $\delta_{\mathrm{ivar}}\gets\max_{i,j}\big|q^{(s)}_{\mathrm{ivar},ij}-\avg{q_{\mathrm{ivar}}}_e\big|$ % SGS.jl:1862-1867
    \State $\bar\rho_e\gets\max(|\avg{q_1}_e|,\epsilon)$;\ $\bar p_e\gets(\gamma-1)\max\!\big(\avg{q_5}_e-\tfrac{\avg{q_2}_e^2+\avg{q_3}_e^2+\avg{q_4}_e^2}{2\bar\rho_e}-\tfrac{\avg{q_6}_e^2+\avg{q_7}_e^2+\avg{q_8}_e^2}{2},0\big)$;\ $\bar c_e\gets\sqrt{\gamma\bar p_e/\bar\rho_e}\ \big(\text{or }\sqrt{(\gamma\bar p_e+\langle q_6\rangle_e^2+\langle q_7\rangle_e^2+\langle q_8\rangle_e^2)/\bar\rho_e}\ \text{with :dsgs\_fast\_floors}\big)$ % SGS.jl:1880-1884; with :dsgs_fast_floors (blast, shock-cloud, jet) c_e = sqrt((gamma p_e + |<B>_e|^2)/rho_e), SGS.jl:1883-1884
    \State $(\sigma_1,\dots,\sigma_8)\gets r_{\rm loc}\,\big(\bar\rho_e,\ \bar\rho_e\bar c_e,\ \bar\rho_e\bar c_e,\ \bar\rho_e\bar c_e,\ \bar\rho_e\bar c_e^2,\ \sqrt{\bar\rho_e}\,\bar c_e,\ \sqrt{\bar\rho_e}\,\bar c_e,\ \sqrt{\bar\rho_e}\,\bar c_e\big)$ \Comment{floors on the spread; $r_{\rm loc}$ = \texttt{:dsgs\_local\_rel}, default 1} % SGS.jl:1885-1894; rhs.jl:2069
    \Comment{if \texttt{:dsgs\_thermal\_residual}, $r \leftarrow \max(r, \|\mathrm{Res}_{\rho e}\| / \max(\delta_{\rho e}, r\_{\rm loc} \gamma \bar{p}_e)$)}
    \State $D_{\mathrm{ivar}}\gets\max(\delta_{\mathrm{ivar}},\sigma_{\mathrm{ivar}})+\epsilon$,\ $\mathrm{ivar}=1,\dots,8$;\ \ $\epsilon=10^{-16}$ % SGS.jl:1885-1896, 1762
    \State $r\gets0$;\ $\lambda_e\gets0$                                      % SGS.jl:1837, 1839
    \For{each node $(i,j)$ of $\Omega_e$, $i,j=1,\dots,N$}                    % SGS.jl:1920-1922
      \For{$\mathrm{ivar}=1,\dots,8$}                                         % SGS.jl:1757, 1925
        \State $\mathrm{Res}\gets\big|\alpha_0q^{(s)}_{\mathrm{ivar},ij}+\alpha_1q^{n-1}_{\mathrm{ivar},ij}+\alpha_2q^{n-2}_{\mathrm{ivar},ij}-\mathrm{RHS}^e_{{\rm DSGS},\mathrm{ivar},ij}/(\omega_i\omega_jJ_{ij})\big|$ % SGS.jl:1923,1926; rhs.jl:141-155
        \State \algorithmicif\ node $(i,j)$ on a non-periodic boundary \algorithmicthen\ $\mathrm{Res}\gets0$ % rhs.jl:331-336, 371-448
        \State $r\gets\max(r,\ \mathrm{Res}/D_{\mathrm{ivar}})$                                         % SGS.jl:1927-1928
      \EndFor
      \State $\lambda_e\gets\max\big(\lambda_e,\ |\mathbf v_{ij}|+c_{f,ij}\big)$,\ \ $c_f=\sqrt{(\gamma p+|\mathbf B|^2)/\rho}$ % SGS.jl:1932-1943
    \EndFor
    \State $\mu|_e\gets\max\!\Big(C_{\min}\Delta_e\lambda_e,\ \max\big(0,\min(C_{2}\Delta_e\lambda_e,\ C_1\Delta_e^2\max(r-c,0))\big)\Big)$ % SGS.jl:1963-1966, 1977-1978, 731-732
    \State $\mu_{\mathrm{ivar}}|_e\gets\mu|_e$,\ $\mathrm{ivar}=1,\dots,9$ \Comment{times \texttt{:$\mu$}$_{\mathrm{ivar}}$} % SGS.jl:1992, 2010, 2027, 2051-2057, 2069-2074
  \EndFor
\EndIf
\For{each element $\Omega_e$} \Comment{viscous RHS, every stage, on $q^{(s)}$}  % rhs.jl:2108 -> 2460
  \For{$\mathrm{ivar}=1,\dots,9$;\ each quadrature node $(k,l)$ of $\Omega_e$}                        % rhs.jl:2529-2535, 3834-3837
    \State $\nabla f\big|_{kl}\equiv\big(\xi_x\,\partial_\xi f+\eta_x\,\partial_\eta f,\ \xi_y\,\partial_\xi f+\eta_y\,\partial_\eta f\big)_{kl}$, $\partial_\xi f\big|_{kl}=\textstyle\sum_{m}d\psi_{m,k}f_{ml}$, $\partial_\eta f\big|_{kl}=\sum_{m}d\psi_{m,l}f_{km}$ % rhs.jl:3904-3910 (ivar=4), 4051-4058 (others); user_primitives! is the identity, rhs.jl:2480-2486, problems/MHD/*/user_primitives.jl
    \State $(F^v_{1,\mathrm{ivar}},F^v_{2,\mathrm{ivar}})_{kl} \gets \mu_{\mathrm{ivar}}|_e\,\nabla q^{(s)}_{\mathrm{ivar}}|_{kl}$ % rhs.jl:3826-3832 (no tau, no tau.u with :dsgs_conserved), 3936-3937 (ivar=4), 4044-4061 (others); SGS.jl:583 (no rho factor)
    \State $(\tilde F^\xi,\tilde F^\eta)_{\mathrm{ivar},kl} \gets \omega_k\omega_l J_{kl}\big(\xi_x F^v_1+\xi_y F^v_2,\ \eta_x F^v_1+\eta_y F^v_2\big)_{\mathrm{ivar},kl}$ % rhs.jl:3840, 4065-4066
  \EndFor
  \State $\mathrm{VISC}^e_{\mathrm{ivar},ij}\gets-\sum_{k=1}^{N}d\psi_{i,k}\,\tilde F^{\xi}_{\mathrm{ivar},kj}-\sum_{l=1}^{N}d\psi_{j,l}\,\tilde F^{\eta}_{\mathrm{ivar},il}$,\ \ $i,j=1,\dots,N$ % rhs.jl:4068-4073 (rhs_diffξ_el[iel,i,l] -= dψ[i,k]*F̃ξ[k,l]; rhs_diffη_el[iel,k,i] -= dψ[i,l]*F̃η[k,l]), 2540
\EndFor
\State $\mathrm{RHS}\gets\mathrm{RHS}+\mathrm{DSS}(\mathrm{VISC}^e)$ \Comment{then $M^{-1}$} % rhs.jl:1318-1319
\end{algorithmic}
\end{algorithm}

\subsection{On the meaning and value of coefficients}
Dao and Nazarov report the nodal first-order viscosity $\nu_i^{1st,n}$ at time-level $n$ and node $i$ to be a function of the largest eigenvalue $\lambda_{\rm max}$ of the inviscid MGD equations as:

\begin{equation}
    \nu_i^{1st,n} = C_{\rm max}h_i \lambda_{\rm max}^n,
\end{equation}
where $C_{\rm max} = 0.5$ ($C_{2}$ in \eqref{eq:mumax}) translates into the viscosity for a first-order Lax-Friedrichs scheme for the system of \cite{dao2022high}, without GLM, and 
\begin{equation}    
\lambda_{\rm max} = \max_{i=1,\dots,8}|(
\lambda_{1,8} = \boldsymbol{u}\cdot\boldsymbol{n} \mp c_f, \quad
\lambda_{2,7} = \boldsymbol{u}\cdot\boldsymbol{n} \mp c_a, \quad
\lambda_{3,6} = \boldsymbol{u}\cdot\boldsymbol{n} \mp c_s, \quad
\lambda_{4,5} = \boldsymbol{u}\cdot\boldsymbol{n})|,
\end{equation}
where $c_{f,s}$ indicate, respectively, the fast and slow wave speeds  \eqref{eq:cfs} whereas
\begin{equation*}
c_a = \frac{\bf{B\cdot n}}{\sqrt{\rho}}
\end{equation*}
is the Alfv\'en wave speed.
Some readers may need it in their own model to allow a stabilizing effect before the first two steps have been stored, but it is not necessary. We did not use it. 
% This first-order viscosity is the what we use for the first two time-steps instead if the residual-based because we do not yet have the values of $q^{n-1}$ and $q^{n-2}$. In our implementation, a small value of $C_{min} = 0.03$ proved to be sufficient to remove small nodal noise upstream of the first strong shock in the one-dimensional Brio-Wu's magnetic shock tube. Although this value may be tuned, a small percentage of a background Lax-Friedrichs diffusion suffices to remove noise in those regions where the residual is zero.  

% \subsection{Asymptotic behavior}
% {\color{red} NOT CLEAR}Two limits characterize the model. Where the solution is smooth and resolved, $\Linf{R_i}{\Omega_e} = \mathcal{O}(h^{N}) + \mathcal{O}(\Delta t^2)$, so $\mu_{\mathrm{res}} = \mathcal{O}(h^{N+2})$ and the model vanishes faster than any consistency error of the scheme: \dsgs\ does not degrade the formal order of accuracy. Across an under-resolved discontinuity the residual scales as $\mathcal{O}(1/\Delta_e)$, so $\mu_{\mathrm{res}} = \mathcal{O}(\Delta_e)$ and the cap \eqref{eq:mumax} is of the same order; the model then behaves like a first-order shock viscosity, spreading a discontinuity over a fixed number of collocation points independent of $h$. This is the standard design target of residual-based artificial viscosity \cite{nazarov2013residual,guermond2011entropy}.
%%=============================================================================
\section{Numerical tests}
\label{sec:numTests}
The effectiveness of the shock capturing at different polynomial orders is measured by means of classical benchmarks in numerical MGD. All simulations used the explicit, fourth-order, 2N-storage, RK scheme by Carpenter and Kennedy \cite{carpenter1994fourth}: {\tt CarpenterKennedy2N54()} from {\tt DifferentialEquations.jl} \cite{rackauckas2017differentialequations}.
A collection of tests for MGD can be found in \cite{balsara2001total}.

%%=============================================================================
% \subsection{Alfv\'en wave convergence test}
%    3D not for now:
%
% The Alfv\'en wave admits exact solution and hence allows for a convergence analysis \cite{toth2000b, derigs2018ideal, derigs2016novel}.

% \begin{align}
% \varrho = 1, \qquad
% \boldsymbol{v} = v_\perp\bigl(-\sin\alpha,\ \cos\alpha,\ 0.1\cos(2\pi(x_\perp + t))\bigr), \qquad
% p = 0.1, \\
% \boldsymbol{B} = (\cos\alpha + v_1,\ \sin\alpha + v_2,\ v_3),
% \end{align}

%%=============================================================================
\subsection{Smooth Alfv\'en wave test \cite{toth2000b}}
\begin{figure}[htbp]
  \centering
    \includegraphics[width=\textwidth]{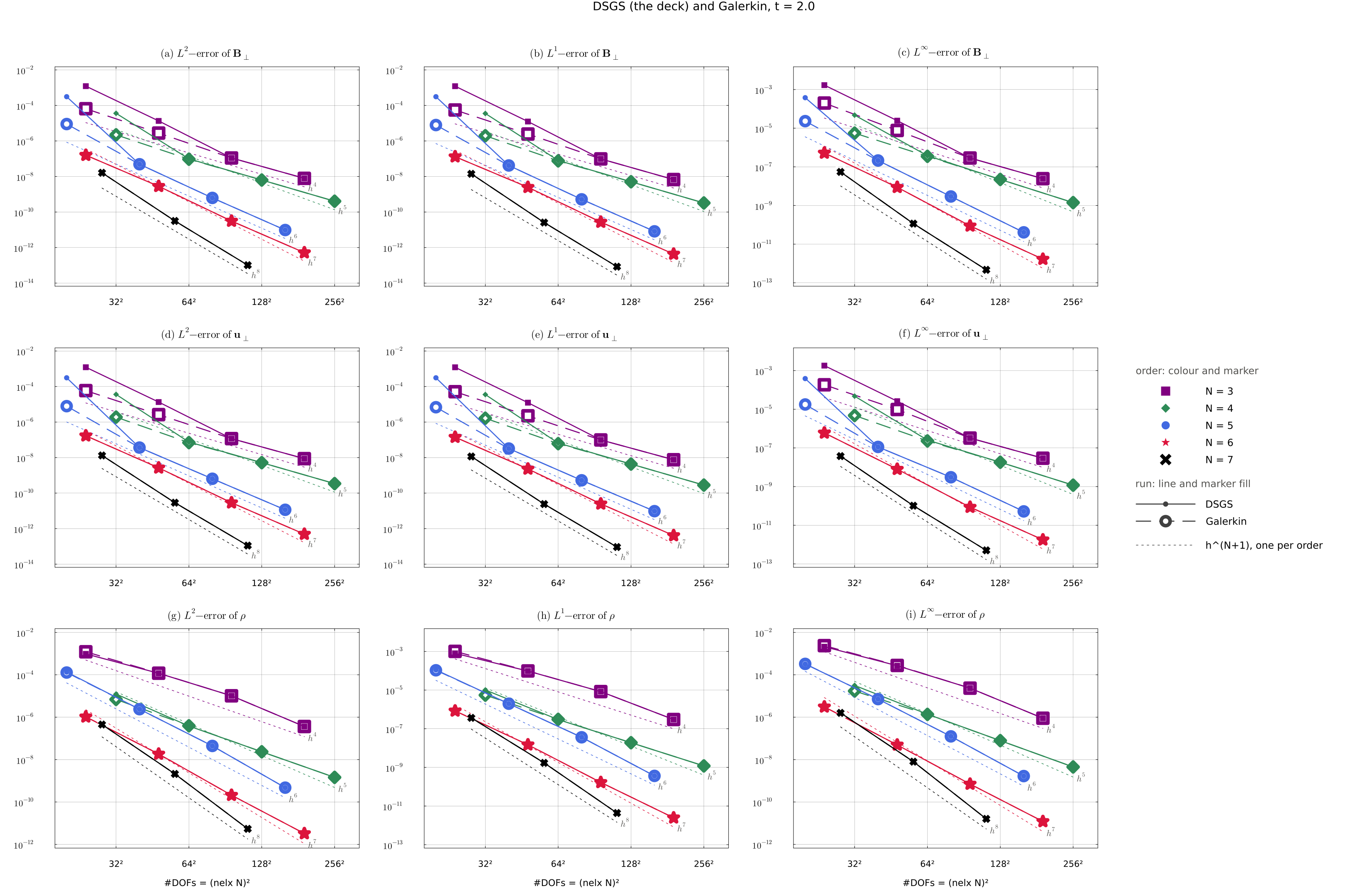}
  \caption{Alfv\'en wave error norms. Columns: $L_2$, $L_1$, and $L_{\infty}$. Rows: $B\perp$, $u\perp$, and $\rho$.}
  \label{fig:alfvenL2rho}
\end{figure}

\begin{figure}[htbp]
  \centering
    \includegraphics[width=\textwidth]{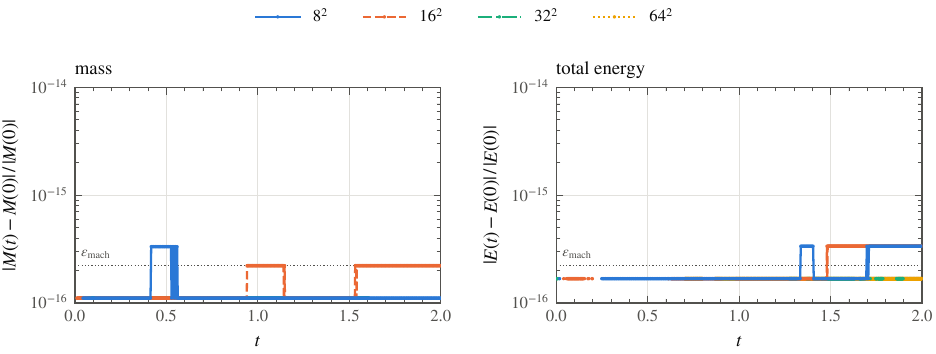}
  \caption{Alfv\'en wave: conservation properties.}
  \label{fig:alfvenConservation}
\end{figure}

The effect of the shock capturing on a smooth problem is measured by means of the error convergence for the circularly polarized Alfv\'en wave test by T\'oth \cite{toth2000b} using the configuration of Babbar and Ranocha \cite{babbar2026compact} for direct comparison against another Galerkin solution (albeit discontinuous in the case of Babbar and Ranocha).
Unlike the linearly polarized traveling Alfv\'en waves, the circularly polarized waves are analytic solutions to the magnetohydrodynamic equations for arbitrary amplitudes \cite{toth2000b}.
The polarized wave has unit wavelength and travels with angle $\alpha=45^o$ with respect to the $x$-axis of the doubly-periodic domain $\Omega = [0, \sqrt{2}]^2$ until final time $t_f = 2$. The magnetized fluid has a thermodynamic constant $\gamma=5/3$ and the initial conditions are obtained by replacing $t$ with $0$ in the exact solution defined below:
\begin{equation}
  \rho(x,y,t) = 1,
  \qquad
  p(x,y,t) = 0.1,
  \qquad
  \psi(x,y,t) = 0,
\end{equation}
\begin{equation}
  \bm{u}(x,y,t) =
  \begin{pmatrix}
    -0.1\sin\phi\,\sin\alpha\\[2pt]
    \phantom{-}0.1\sin\phi\,\cos\alpha\\[2pt]
    \phantom{-}0.1\cos\phi
  \end{pmatrix},
  \qquad
  \bm{B}(x,y,t) =
  \begin{pmatrix}
    \cos\alpha - 0.1\sin\phi\,\sin\alpha\\[2pt]
    \sin\alpha + 0.1\sin\phi\,\cos\alpha\\[2pt]
    0.1\cos\phi
  \end{pmatrix},
\end{equation}
where 
\begin{equation}
    \alpha = \frac{\pi}{4},
    \qquad
    \phi(x,y,t) = 2\pi\,(x_\perp + t),
    \qquad
    x_\perp = x\cos\alpha + y\sin\alpha,
\end{equation}
for
\begin{equation}
  (x,y)\in\Omega=\Big[0,\tfrac{1}{\cos\alpha}\Big]\times\Big[0,\tfrac{1}{\sin\alpha}\Big]=\big[0,\sqrt{2}\,\big]^2\ \text{(periodic)},
  \qquad
  t\in[0,2].
\end{equation}
Fig.~\ref{fig:alfvenL2rho} shows the $L_2$, $L_1$, and $L_{\infty}$ error norms for density, and velocity and magnetic field in the transverse ($u_\perp, B_\perp$) direction to the wave front for polynomial orders ranging between 3 and 7. At sufficiently effective resolution the \dsgs solution coincides with the non-viscous solution. This is expected for a smooth problem. For this to happen, the \dsgs coefficient must be zero everywhere as explained in Remark~\ref{rmk:cutoff}. We verified this by running the same simulations with a zero cutoff $c$ and found that the convergence rate is indeed negatively affected. Mass and energy are shown to be conserved in Fig.~\ref{fig:alfvenConservation}.

\subsection{Brio-Wu MGD Shock Tube Problem \cite{brio1988upwind}}
\label{sec:brioWu}
The Brio-Wu shock tube problem is the magnetic analogue of the Sod's tube \cite{sod1978survey} in classical gasdynamics. The dynamics is simulated in $\Omega = [0, 1]$ for $t \in [0, 0.1]$ using different polynomial orders and values of $C_{\rm min}$ and $C_{\rm 1}$ for a fluid whose ratio of specific heats is $\gamma = 2$.
The sharp initial conditions are:

\begin{gather}
  (\rho,\ u,\ p,\ B_y) =
  \begin{cases}
    (1,\ 0,\ 1,\ 1),          & x < 0.5,\\
    (0.125,\ 0,\ 0.1,\ -1),   & x \ge 0.5,
  \end{cases} \\[4pt]
  v = w = 0, \qquad B_x = 0.75, \qquad B_z = 0, \\[4pt]
  E = \frac{p}{\gamma - 1} + \frac12\rho u^2 + \frac12 |\mathbf{B}|^2.
\end{gather}
Notice that $\nabla\cdot \textbf{B}=\partial B_x/\partial x = 0$ by construction in 1D for a constant $B_x = 0.75$. Because no cleaning is needed, the system does not include the $\psi$ equation listed in the general system \eqref{eq:mhd}.

Four simulations are run with the same number of degrees of freedom (i.e. approximately the same effective resolution regardless of the order) achieved using 150 elements of order 4, 120 elements of order 5, 100 of order 6, and 86 elements of order 7. The notion of effective resolution indicates the average node spacing between two neighboring LGL nodes in a SEM mesh.

\begin{figure}[htbp]
  \centering
    \includegraphics[width=\textwidth]{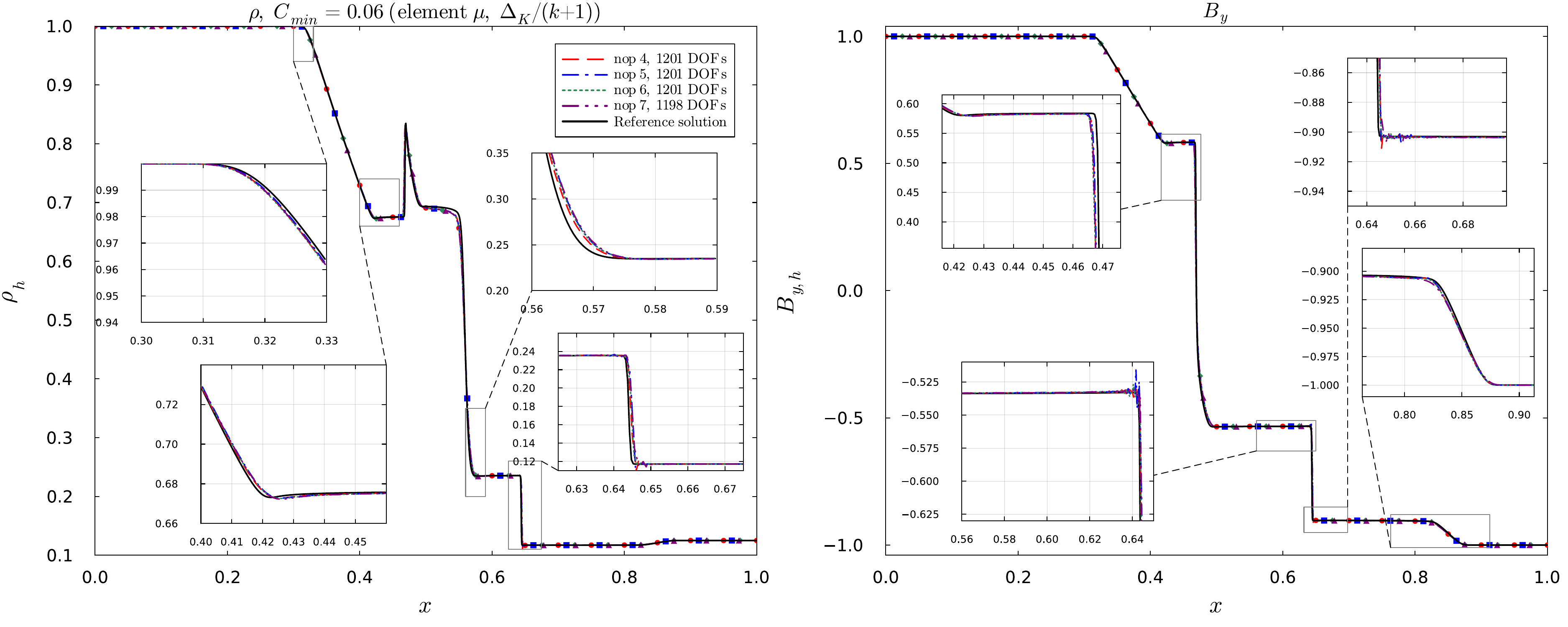}
  \caption{Brio-Wu shock tube. Superposition of the HLL reference solution against the stabilized numerical solution obtained for different orders and total number of grid points. The value of $C_{\rm min}$ is consequential on the level of oscillations in the proximity of the shocks. Scaling by $C_{\rm min}=0.06$ leads to a smoother solution than $C_{\rm min}=0.03$ which, however, still yields an acceptable solution albeit more oscillatory. See Fig.~\ref{fig:brio2} below.}
  \label{fig:brio1}
\end{figure}
\begin{figure}[htbp]
  \centering
    \includegraphics[width=\textwidth]{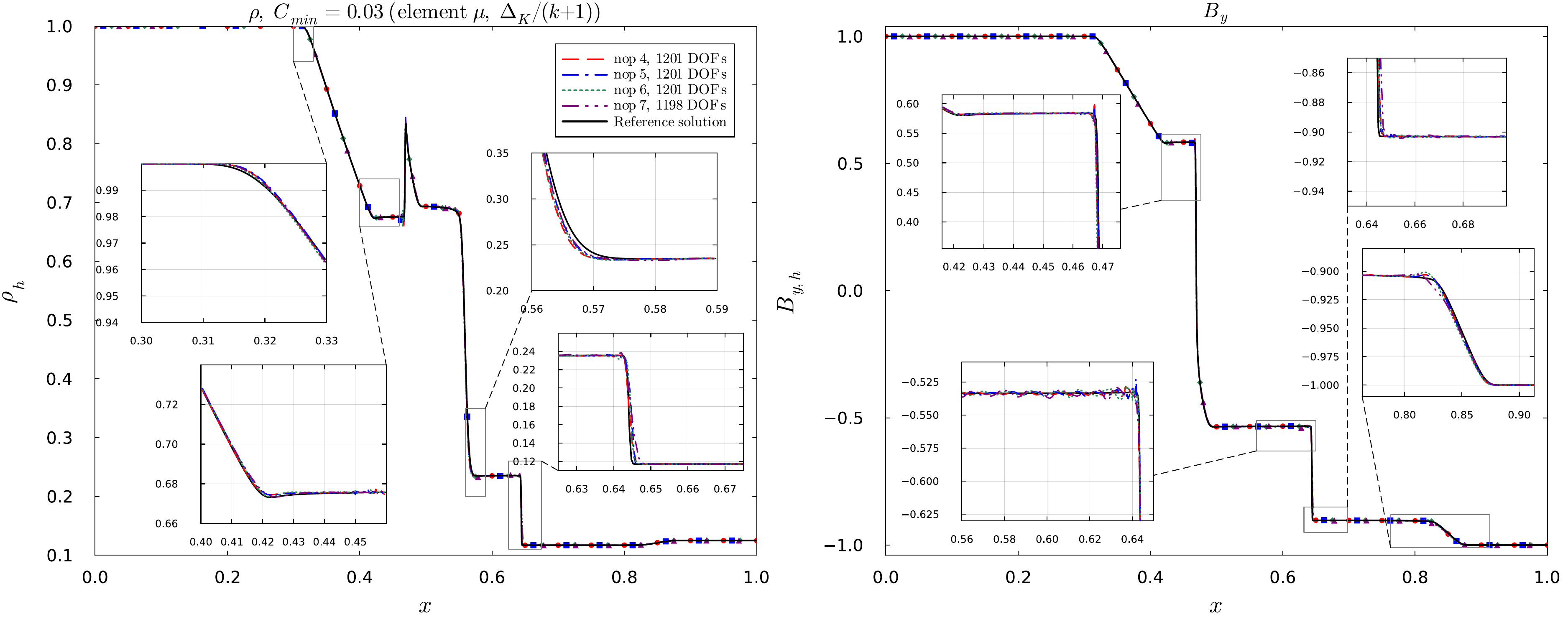}
  \caption{Like Fig.~\ref{fig:brio1} but for $C_{\rm min}=0.03$.}
  \label{fig:brio2}
\end{figure}
\begin{figure}[htbp]
  \centering
    \includegraphics[width=0.49\textwidth]{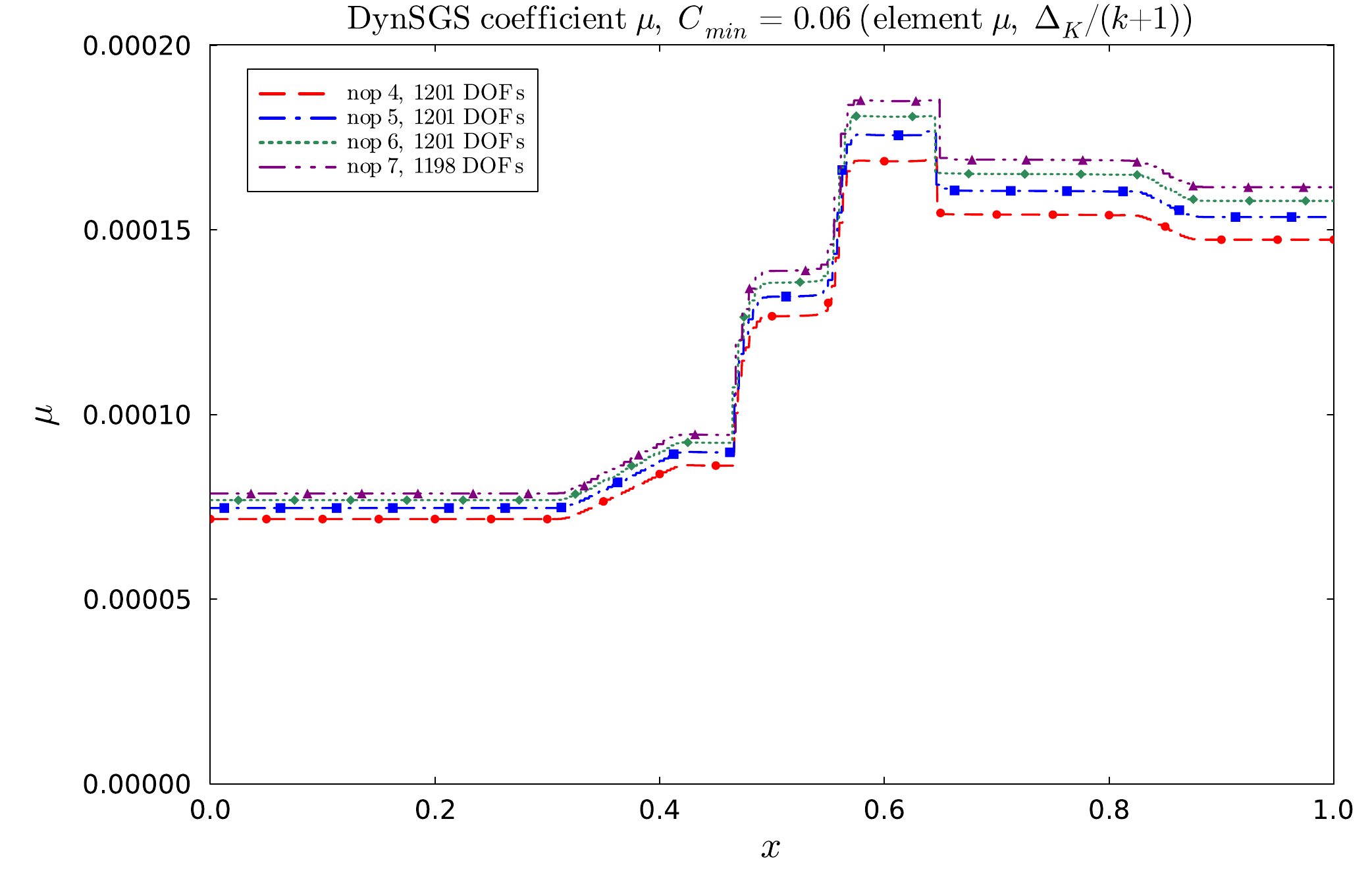}
    \includegraphics[width=0.49\textwidth]{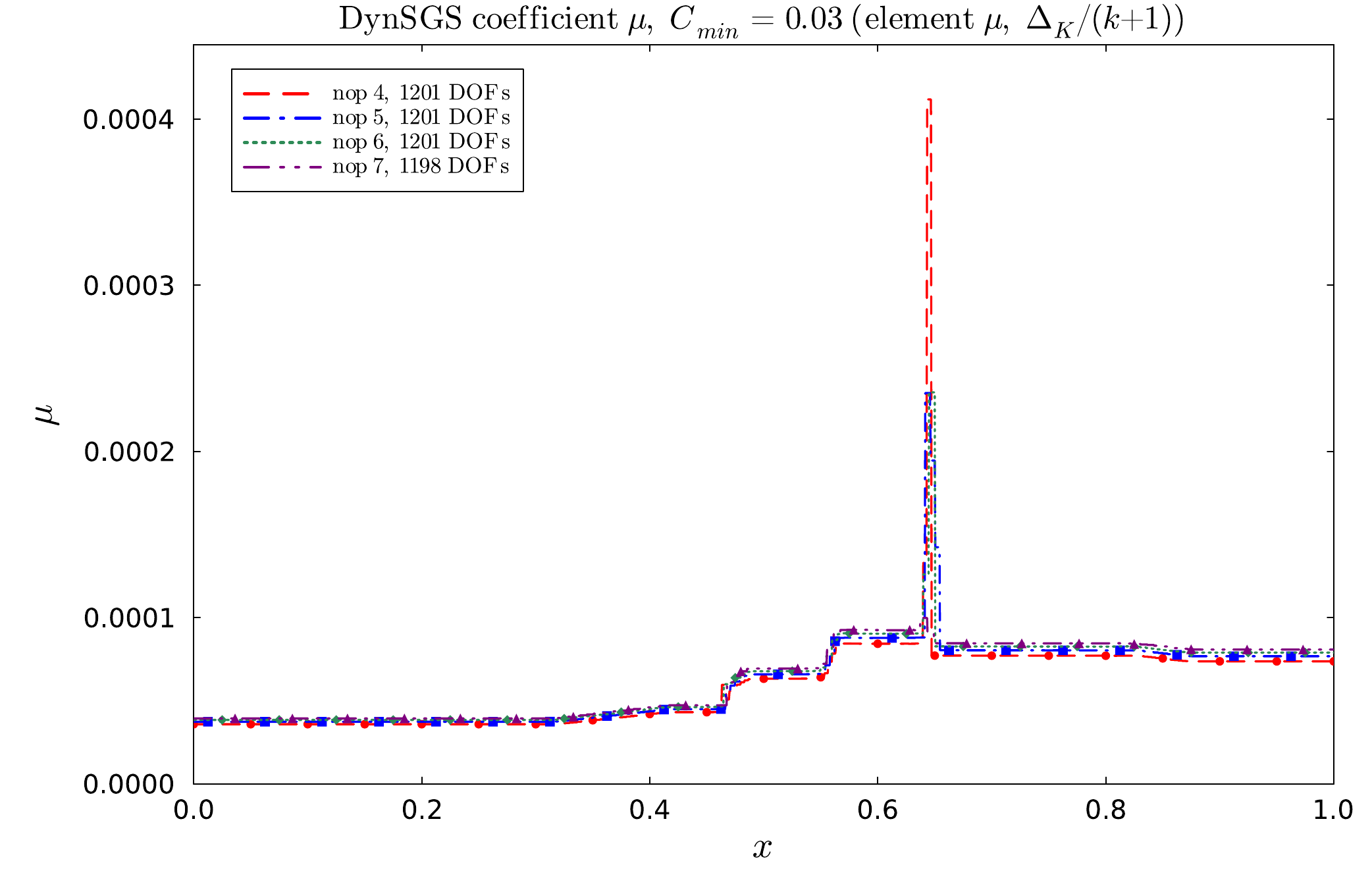}
  \caption{Brio-Wu shock tube. Value of $\mu$ as a function of polynomial order and total number of grid points. Left: $C_{\rm min}=0.06$; Right: $C_{\rm min}=0.03$.}
  \label{fig:nuBrioWu}
\end{figure}

The solution at final non-dimensional time $t=0.1$ is shown in Figs.~\ref{fig:brio1} and \ref{fig:brio2} against a reference HLL solution for two values of $C_{\rm min}$. Its value is consequential on the level of oscillations in the proximity of the shocks. Scaling by $C_{\rm min}=0.06$ (Fig.~\ref{fig:brio1}) leads to a smoother solution than $C_{\rm min}=0.03$ (Fig.~\ref{fig:brio2}) which, however, still yields an acceptable solution albeit more oscillatory. 
% Notice that the solutions shown in these plots indicate that $C_1=4.0$ instead of the nominal $C_1=1.0$ defined in the construction of \dsgs; while $C_1=1.0$ yields a stable solution (not shown), $C_1=4.0$ improved it without over-smearing the shocks.
Every conserved variable in $\textbf{q}=(\rho, \rho u, \rho v, \rho w, E, Bx, By, Bz)$ is diffused by $\nabla\cdot(\mu|_{e}\nabla(q))$. The structure of $\mu$ for different orders and total number of grid points is shown in Fig.~\ref{fig:nuBrioWu}.

\subsection{2D Orszag--Tang vortex, \cite{orszag1979small}}
The Orszag--Tang vortex is a standard two-dimensional
MGD benchmark where smooth initial conditions steepen into a system of interacting
shocks by $t = 0.5$ and then into a turbulent, filamented state at $t \approx 1$.
Bormanis \emph{et al.}'s configuration ~\cite{bormanis2024orszag} is used on the
doubly periodic unit square $\Omega=[0,1]^2$ where 
\begin{equation}
  \rho = \frac{\gamma^2}{4\pi},\quad
  p = \frac{\gamma}{4\pi},\quad
  \vv = \big(-\sin 2\pi y,\ \sin 2\pi x,\ 0\big),\quad
  \BB = \big(-B_0\sin 2\pi y,\ B_0\sin 4\pi x,\ 0\big),
  \label{eq:ic}
\end{equation}
with $\gamma = 5/3$, $B_0 = 1/\sqrt{4\pi}$, and $\psi = 0$. The initial magnetic field is point-wise divergence-free. The initial state has unit sound speed, $\max\norm{\vv} = \sqrt{2}$, and minimum plasma $\beta = 5/3$.

The same simulation was run at four different resolutions with $[512^2, 1024^2, 2048^2, 4096^2]$ grid points obtained with $[128^2, 256^2, 512^2, 1024^2]$ spectral elements of order 4. The time steps $\Delta t = [1.0e-4, 5.0e-5, 2.5e-5, 1.25e-5]$ were fixed to preserve an explicit CFL of 0.19 for speed given by  $\max(c_h, |\mathbf{u}|+c_f)$ and the smallest distance between two neighboring nodes.

\begin{figure}[htbp]
  \centering
    \includegraphics[width=\textwidth]{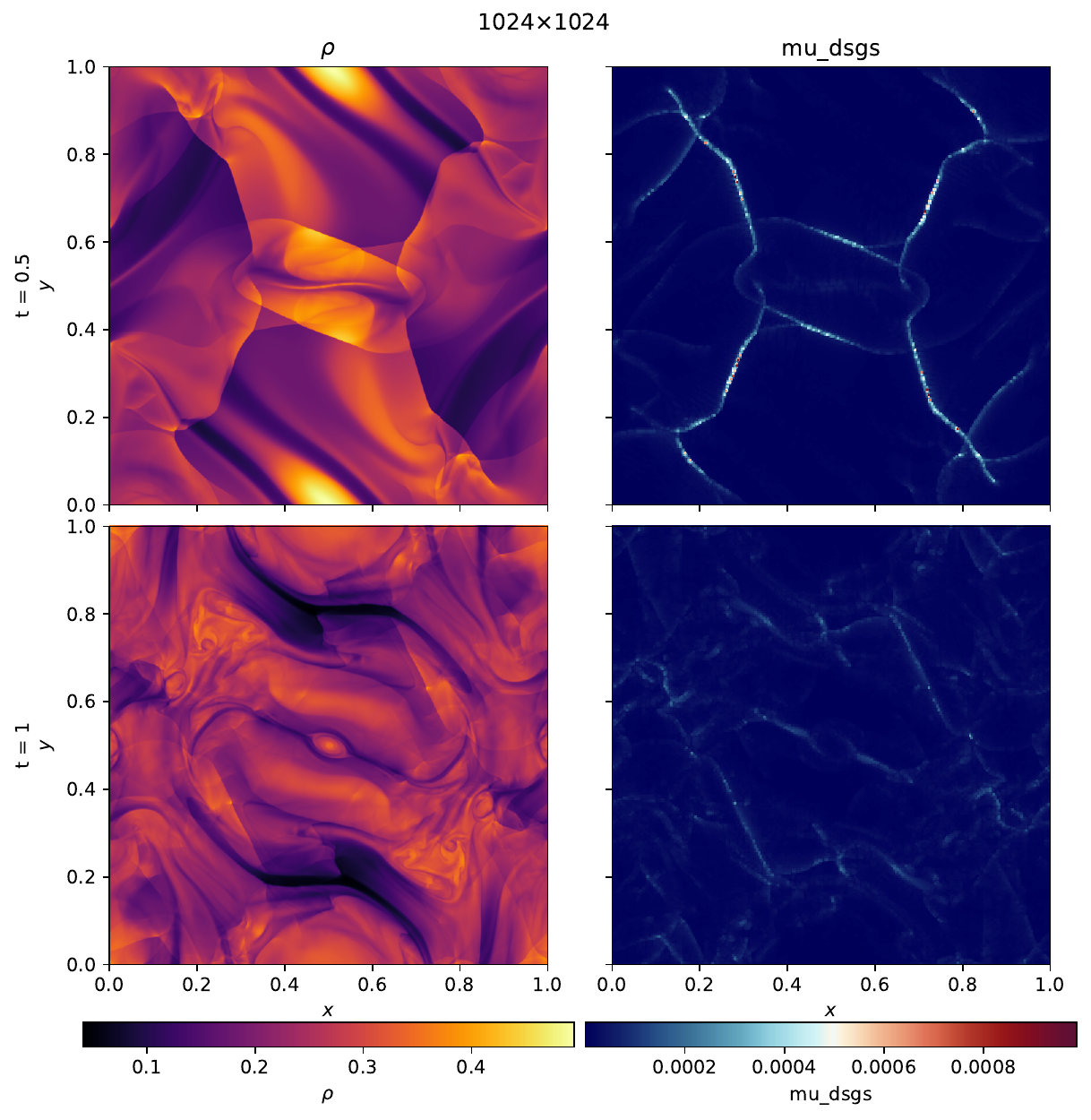}
  \caption{Orszag-Tang's magnetic vortex. Top and bottom left: density at $t = 0.5$ and $t=1.0$. Right column: residual viscosity at the same time levels. Simulation using $256\times 256$ $4^{th}$-order spectral elements ($1024^2$ points) in a unit square.  $\Delta t = 5.0e-5$.}
  \label{fig:tangRho256}
\end{figure}

\begin{figure}[htbp]
  \centering
    \includegraphics[width=\textwidth]{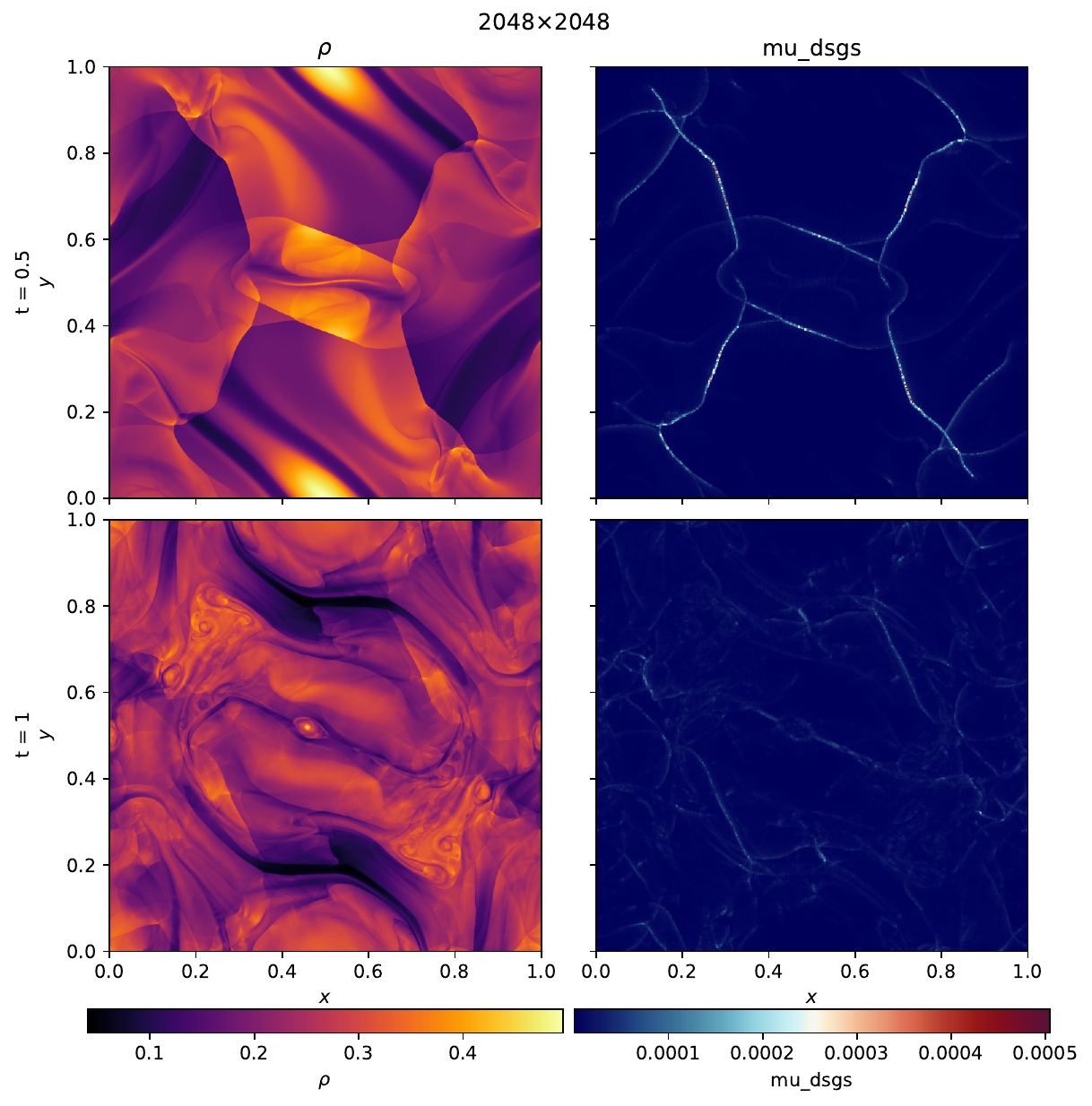}
  \caption{Orszag-Tang's magnetic vortex. Top and bottom left: density at $t = 0.5$ and $t=1.0$. Right column: residual viscosity at the same time levels. Simulation using $512\times 512$ $4^{th}$-order spectral elements ($2048^2$ points) in a unit square. $\Delta t = 2.5e-5$.}
  \label{fig:tangRho512}
\end{figure}

\begin{figure}[htbp]
  \centering
    \includegraphics[width=\textwidth]{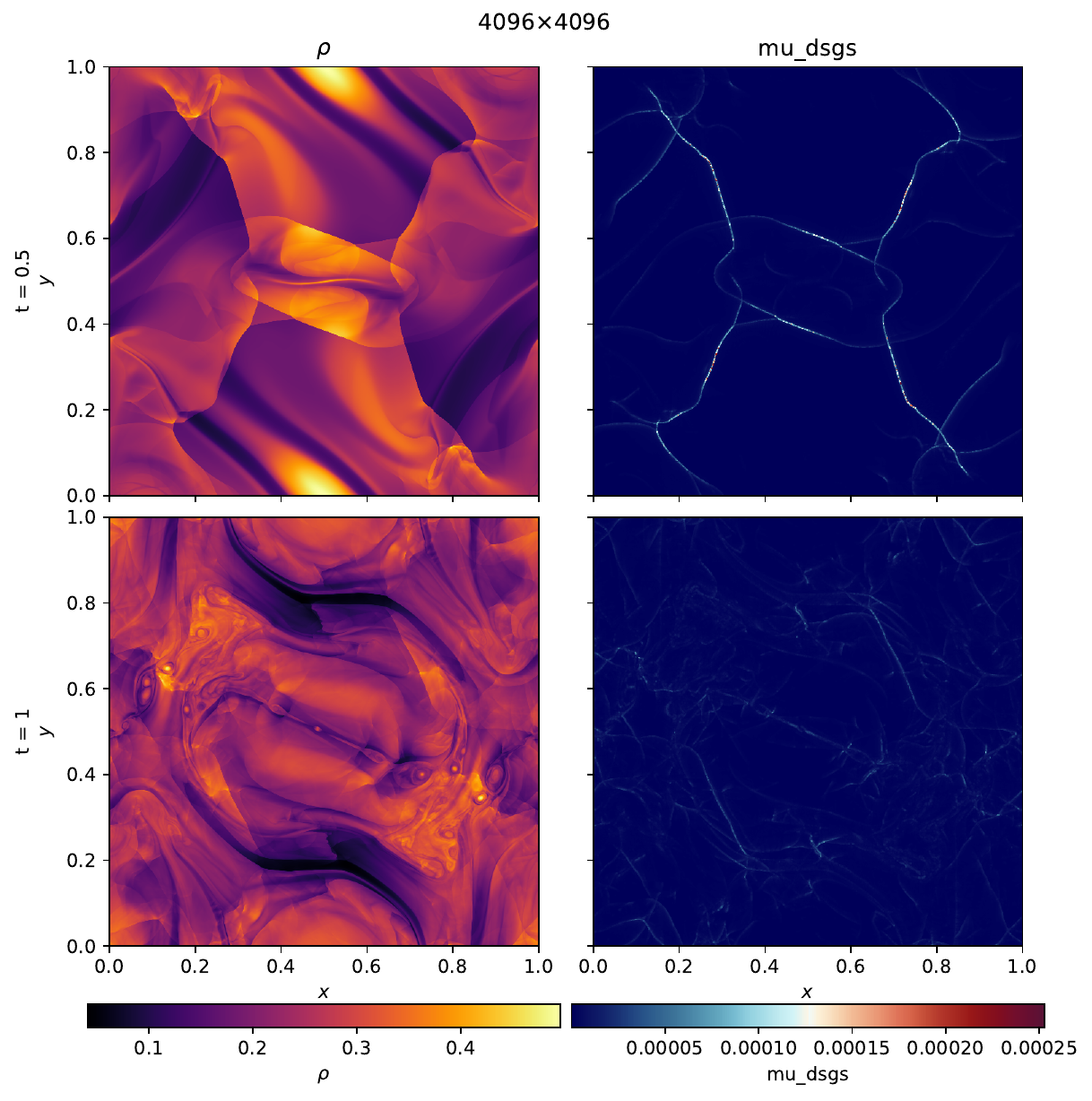}
  \caption{Orszag-Tang's magnetic vortex. Top and bottom left: density at $t = 0.5$ and $t=1.0$. Right column: residual viscosity at the same time levels. Simulation using $1024\times 1024$ $4^{th}$-order spectral elements ($4096^2$ points) in a unit square. $\Delta t = 1.25e-5$.}
  \label{fig:tangRho1024}
\end{figure}

\begin{figure}[htbp]
  \centering
    \includegraphics[width=0.9\textwidth]{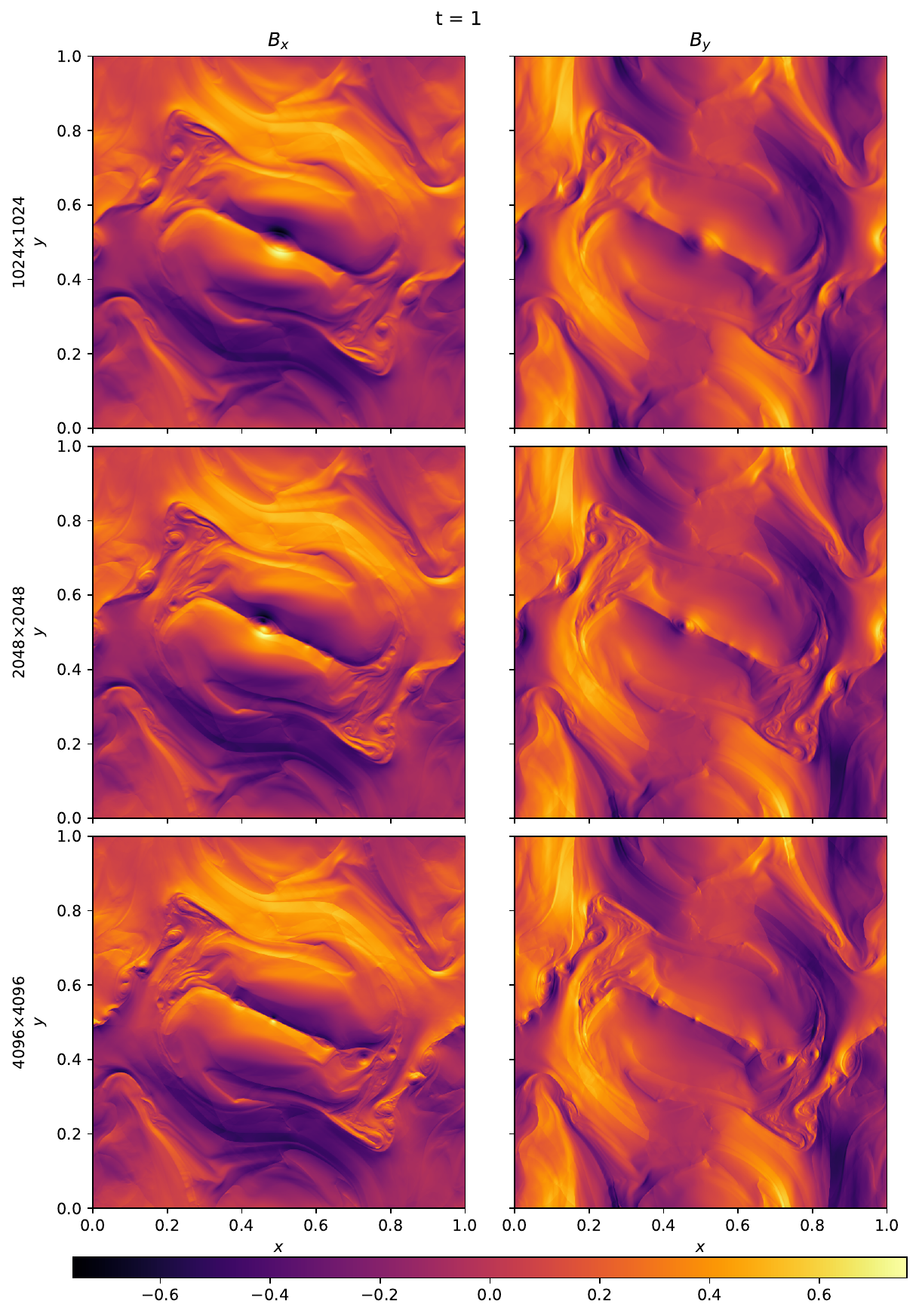}
    \caption{Orszag-Tang's magnetic vortex's $x$ and $y$ components of $\textbf{B}$ at $t=1$. From top: $256\times 256$ elements of order $4$ (i.e. $1024^2$ points), $512\times 512$ elements of order $4$ (i.e. $2048^2$ points), and $1024\times 1024$ elements of order $4$ (i.e. $4096^2$ points).}
  \label{fig:tangBxBy}
\end{figure}

The spatial distribution of the shock capturing is shown next to the density field in Figs.~\ref{fig:tangRho256}-\ref{fig:tangRho1024} at time levels $t=[0.5, 1.0]$ for, respectively, $[1024^2, 2048^2, 4096^2]$ grid points. Fig.~\ref{fig:tangBxBy} shows $B_x$ and $B_y$ for the three highest resolutions at $t=1.0$.
The shock model captures the finest filaments at all resolutions. Results from the literature can be compared, side-by-side, for resolutions up to $450^2$ points in \cite{dao2022high}, and $1025$ points using DG in \cite{babbar2026compact}.

% %128x128 el
% \begin{figure}[htbp]
%   \centering
%     \includegraphics[width=\textwidth]{figures/OT_timegrid_128x128_t0.5_t1.pdf}
%   \caption{Orszag-Tang's magnetic vortex. Top and bottom left: density at $t = 0.5$ and $t=1.0$. Right column: residual viscosity at the same time levels. Simulation using $128\times 128$ $4^{th}$-order spectral elements ($512^2$ points) in a unit square. $\Delta t = 1.0e-4$.}
%   \label{fig:tangRho128}
% \end{figure}

%256x256 el

%512x512 el

%1024x1024 el

\begin{figure}[htbp]
  \centering
    \includegraphics[width=\textwidth]{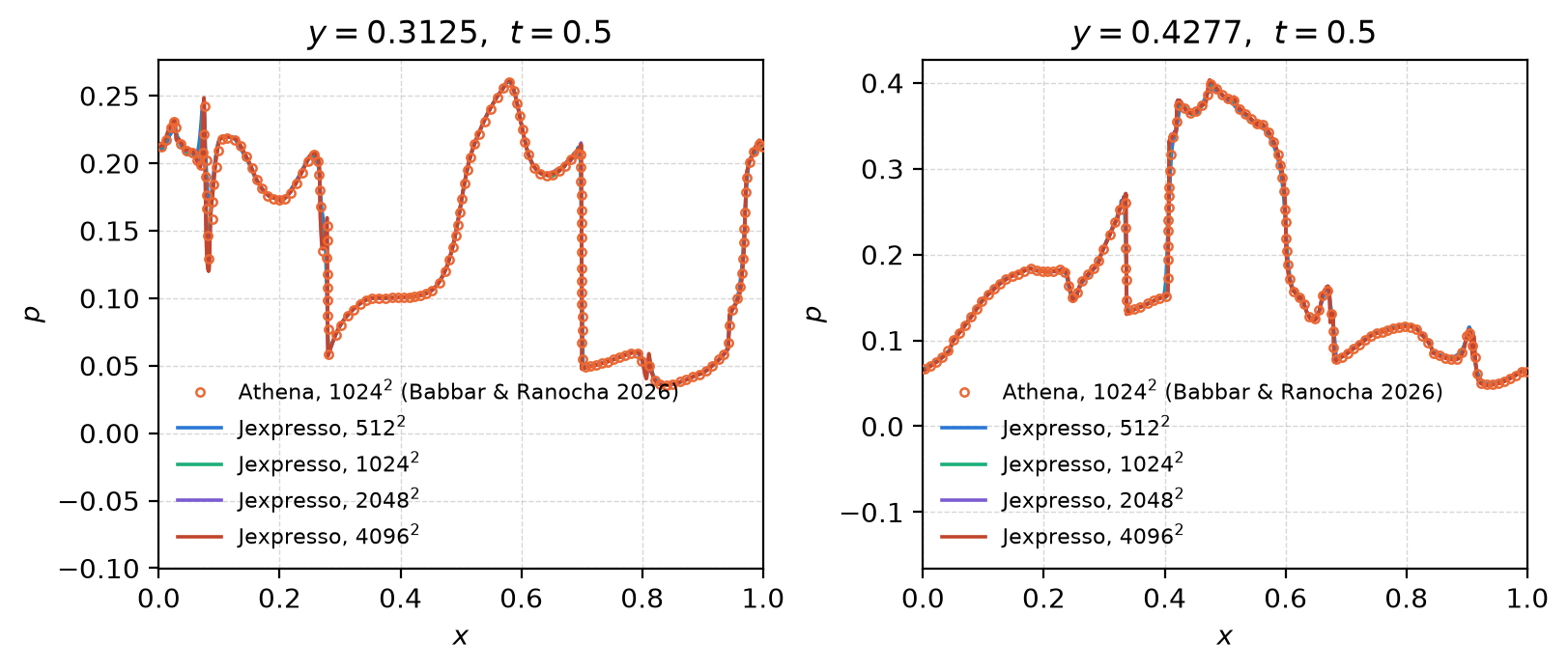}
  \caption{Orszag-Tang's magnetic vortex. Horizontal cut of pressure at levels $y=0.3125$ and $y=0.4277$ and different resolutions superimposed to the results obtained with the Athena code \cite{stone2008athena} by Babbar and Ranocha in \cite{babbar2026compact}.}
  \label{fig:tangCut}
\end{figure}

% OT Cuts
A slice of the pressure field is shown against the data from the well established Athena code by Stone et al. \cite{stone2008athena} in Fig.~\ref{fig:tangCut}.

% \begin{remark}
%     Ainsworth \cite{ainsworth2014dispersive} and Nazarov and Larcher \cite{nazarov2017numerical}  pointed out that for continuous Galerkin we may encounter sub-optimal convergence rate for some problems... 
% \end{remark}

%%=============================================================================
\subsection{Rotor problem \cite{balsara1999staggered}} 
The MGD rotor problem is described in Balsara \cite{balsara1999staggered} and is used to test the model's ability to resolve the torsional Alfv\'en waves. It is a simple model of torsional motion during star formation as presented by \cite{mouschovias1980magnetic}. Pressure and density may become negative if not properly handled, and the risk is ever higher as resolution is increased. The models that fail to solve this problem fail because they lose pressure positivity \cite{toth2000b}. 

\begin{figure}
    \centering
    \includegraphics[width=0.75\linewidth]{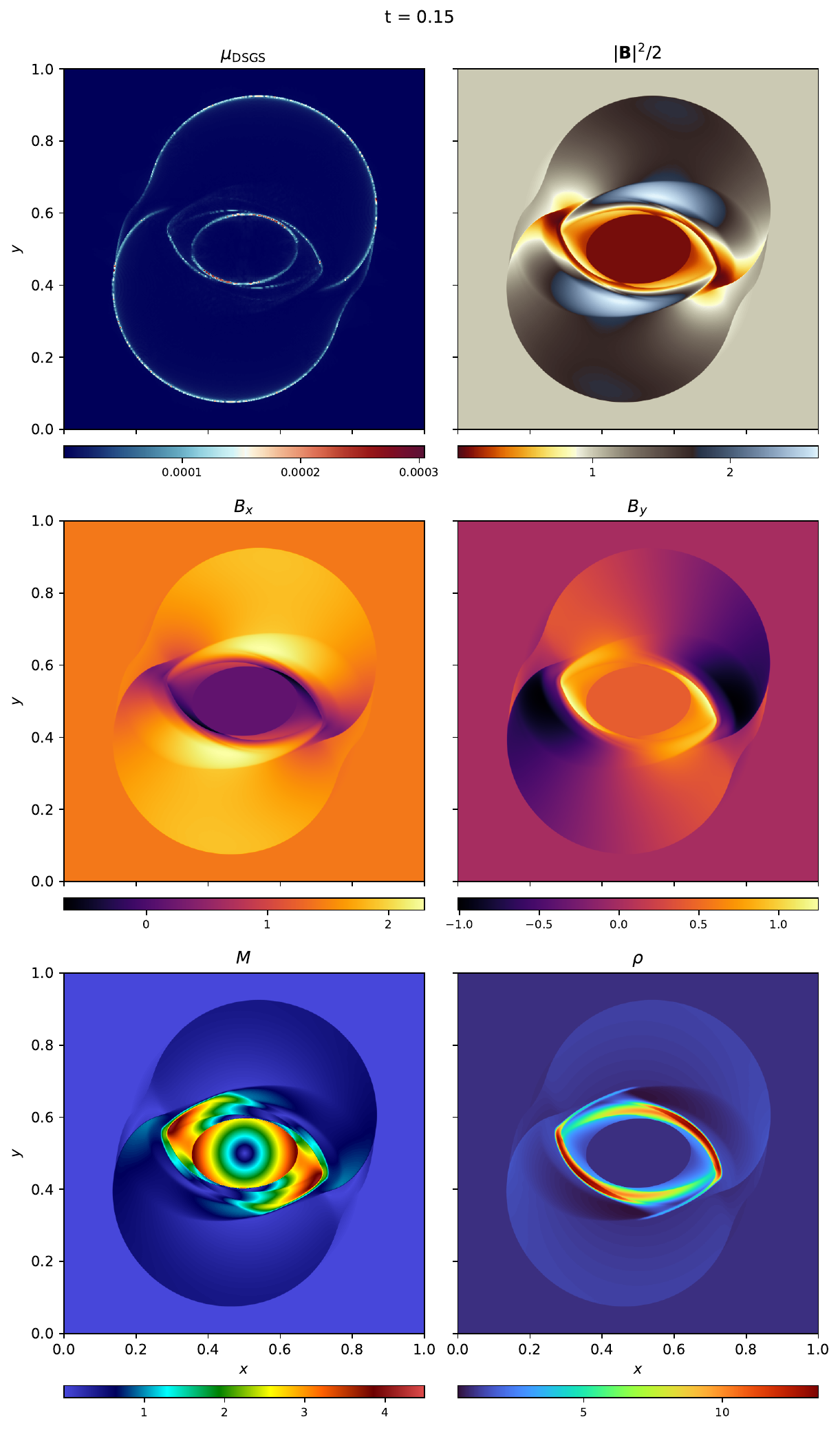}
    \caption{Rotor at $t=0.15$. $512\times 512$ elements of order 4 (i.e. $2048^2$ points). The results can be compared directly against Fig.13 of \cite{derigs2016novel}--DG--, Fig. 7 of \cite{winters2016affordable}--FV--, Fig. 14 of \cite{londrillo2000high}--$3^{rd}$-order upwinding.}
    \label{fig:rotor}
\end{figure}

\begin{figure}
    \centering
    \includegraphics[width=\linewidth]{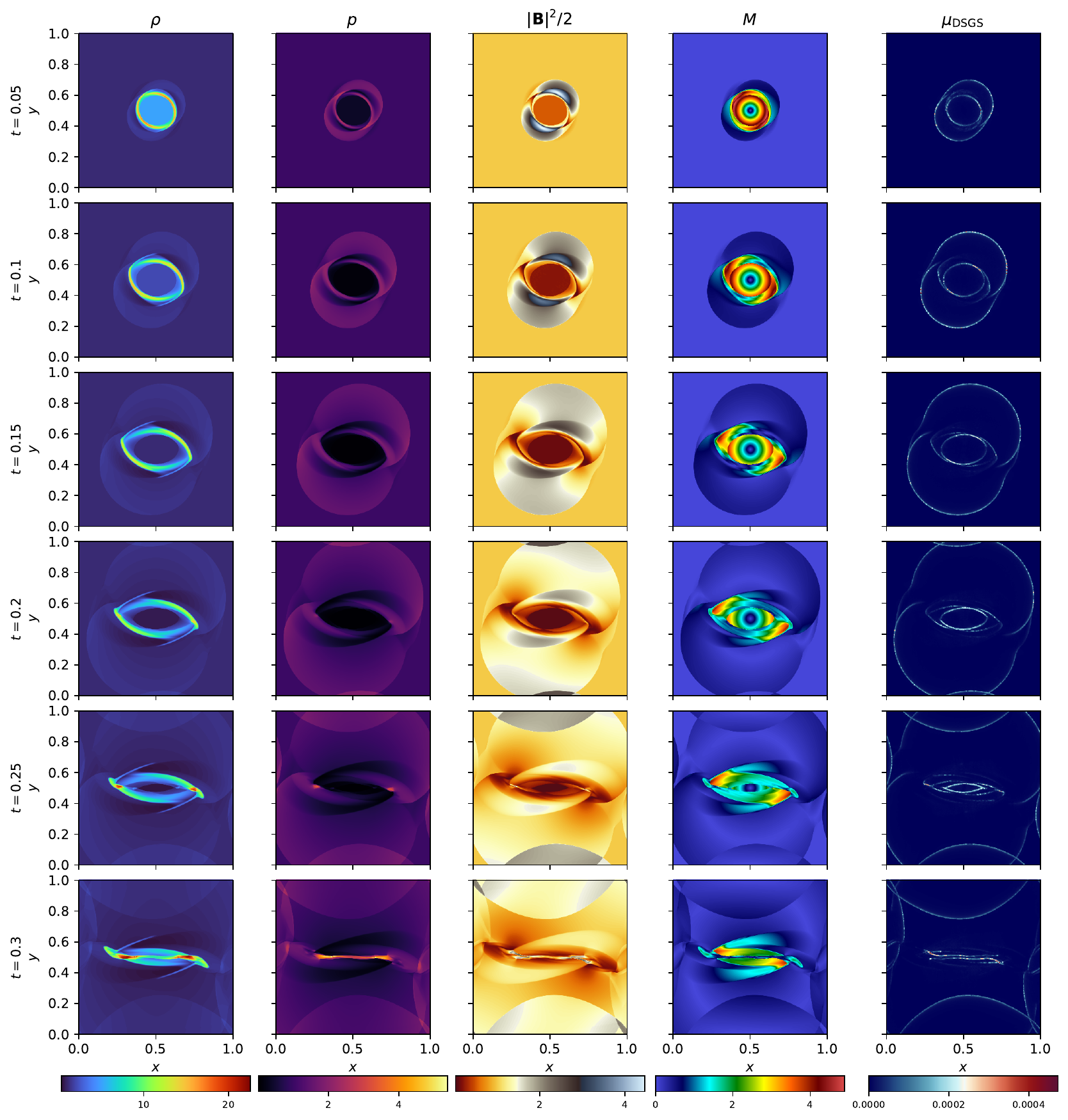}
    \caption{Like Fig.~\ref{fig:rotor} but full time evolution to $t=0.3$.}
    \label{fig:rotor2}
\end{figure}

\begin{figure}
    \centering
    \includegraphics[width=\linewidth]{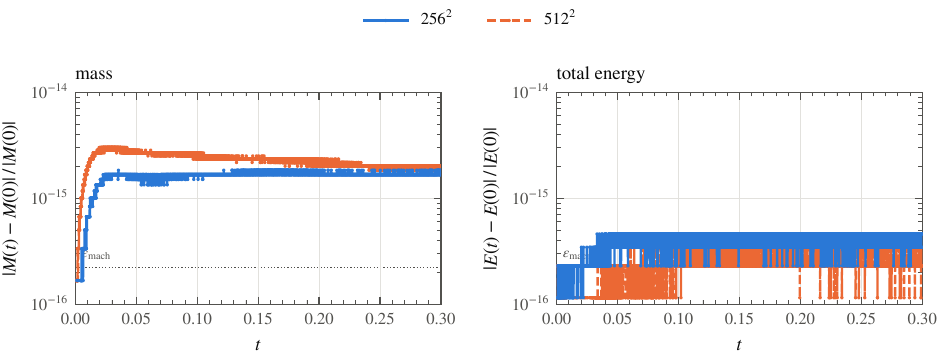}
    \caption{Mass and energy conservation for the rotor solution. The effect of the non-conserving limiter on the mass is evident during the first time steps; its action is reduced as the simulation advances, the conservation at all resolutions converges to the same value.}
    \label{fig:rotor_conservation}
\end{figure}

The rotor is initialized as a rapidly spinning cylinder with a dense core of properties:
\begin{equation*}
(\rho, \boldsymbol{u}, p)|_{\rm t=0} =
\begin{cases}
\left(10,\ \left(\dfrac{u_0}{r_{\rm in}}(0.5 - y),\ \dfrac{u_0}{r_{\rm in}}(x - 0.5)\right)\right) & \text{if } r < r_{\rm in}, \\[10pt]
\left(1 + 9f,\ \left(f\,\dfrac{u_0}{r}(0.5 - y),\ f\,\dfrac{u_0}{r}(x - 0.5)\right)\right) & \text{if } r_{\rm in} \le r < r_{\rm out},
\end{cases}
\end{equation*}
in a still background 
\begin{equation*}
    \left(\rho, \mathbf{u}, p, \mathbf{B}\right) = \left(1, (0,0)^{\rm T} , 1 \left(\frac{5}{\sqrt{4\pi}}, 0 \right)\right)
\end{equation*}
as in Dao and Nazarov \cite{dao2022high}, where $u_0=2$, $f=(r_{\rm out}-r)/(r_{\rm out}-r_{\rm in})$ with inner and outer radii $r_{\rm in}=0.1$ and $r_{\rm out}=0.115$, $\gamma=1.4$, and $p=1$ everywhere. The disc rotation is triggered by an initial centrifugal force imbalance. As it moves, a twisting moment in $\textbf{B}$ is also generated. Each paper describing this problem uses slightly different initial conditions (e.g. \cite{balsara1999staggered}, \cite{kuzmin2020limiting}, others). We use Dao and Nazarov's because of the numerical similarities of their and our models. The results in \cite{dao2022high} are only shown until time 0.15 (Figure~\ref{fig:rotor}). The torsional waves reach the doubly-periodic boundaries at $t=0.3$, causing the collapse shown in Fig.~\ref{fig:rotor2}. \dsgs captures the rotating wave, with results that very well compare against the literature at all time levels. They can be directly compared against Fig.13 of \cite{derigs2016novel}--DG--, Fig. 7 of \cite{winters2016affordable}--FV--, Fig. 14 of \cite{londrillo2000high}--$3^{rd}$-order upwinding, and Fig. 7 of \cite{dao2022high}. The \dsgs results in Figs.~\ref{fig:rotor} and ~\ref{fig:rotor2} are obtained using $512\times 512$ elements of order 4 (i.e. $2048^2$ points). The sharpness of the rotating shocks is well captured by \dsgs, with a clearly localized structure of the dissipation (Top left panel of Fig.~\ref{fig:rotor}).

% \begin{figure}
%     \centering
%     \includegraphics[width=0.75\linewidth]{figures/rotor-iter_4-256x256.pdf}
%     \caption{Rotor at $t=0.15$. $512\times 512$ elements of order 4 (i.e. $2048^2$ points). The results can be compared directly against Fig.13 of \cite{derigs2016novel}--DG--, Fig. 7 of \cite{winters2016affordable}--FV--, Fig. 14 of \cite{londrillo2000high}--$3^{rd}$-order upwinding.}
%     \label{fig:rotor}
% \end{figure}

%%=============================================================================
\subsection{Blast problem \cite{balsara1999staggered}}
\label{sec:blast}
The blast problem is particularly challenging due to the sharp initial pressure jump against a still environment. The initial conditions are defined in the doubly periodic square domain $\Omega = [0,1]^2$ following Balsara and Spicer's setup in \cite{balsara1999staggered}:
\begin{gather}
  r = \sqrt{(x - 0.5)^2 + (y - 0.5)^2}\\[4pt]
  \rho = 1, \qquad \mathbf{u} = (u, v, w) = \mathbf{0}, \qquad
  p =
  \begin{cases}
    1000, & r < 0.1,\\
    0.1,  & r \ge 0.1,
  \end{cases} \\[4pt]
  \mathbf{B} = (B_0, 0, 0), \qquad B_0 = \frac{100}{\sqrt{4\pi}}, \qquad \psi = 0, \\[4pt]
  E = \frac{p}{\gamma - 1} + \frac12\rho|\mathbf{u}|^2 + \frac12|\mathbf{B}|^2
    = \frac{p}{\gamma - 1} + \frac{B_0^2}{2}.
\end{gather}
The fluid at hand has specific heats ratio $\qquad \gamma = 1.4$ and the blast is simulated during $t \in [0, 0.01]$.

\begin{figure}
    \centering
    \includegraphics[width=\linewidth]{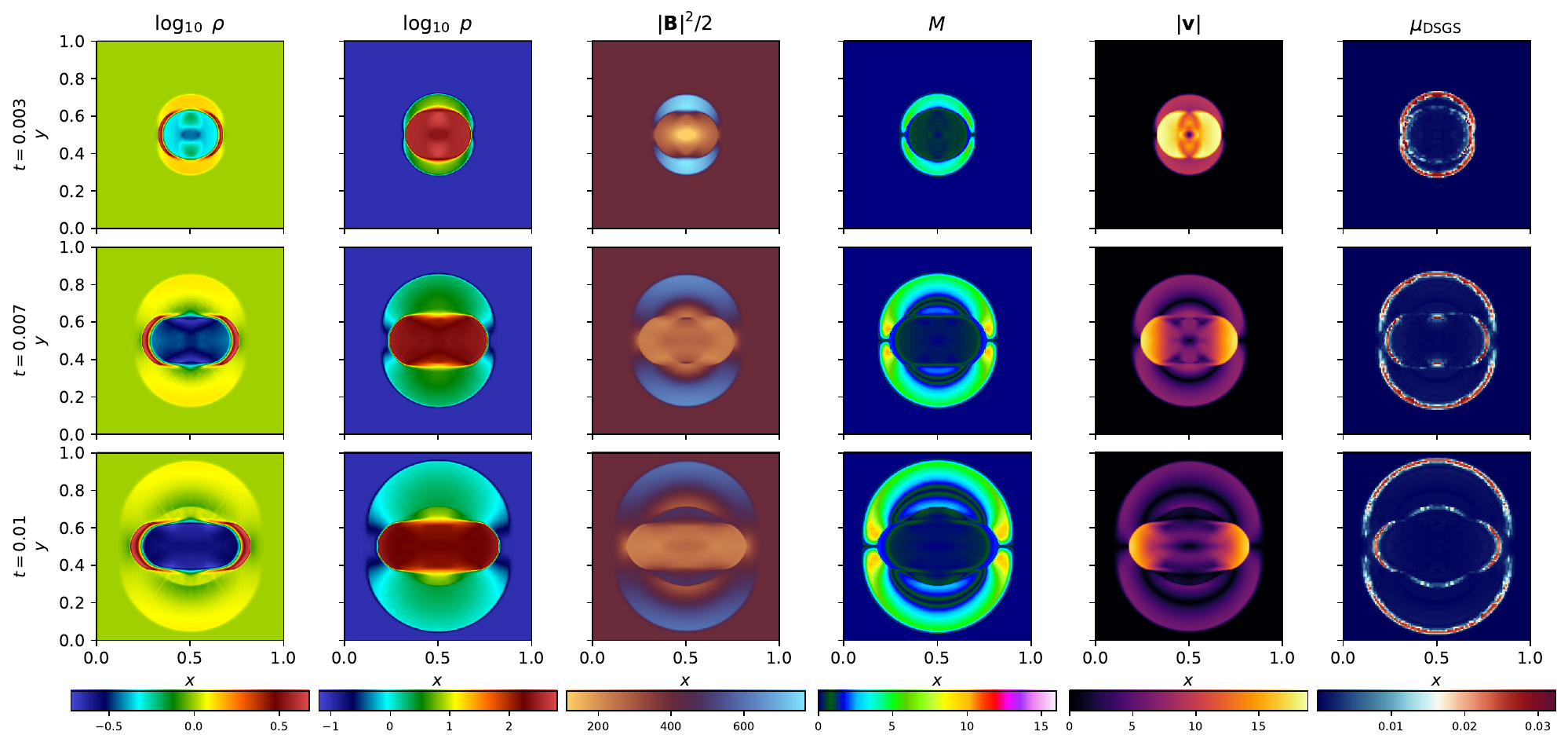}
    \caption{Blast with $128\times 128$ elements of order 4 (i.e. $512\times 512$ points).}
    \label{fig:blast1}
\end{figure}

% \begin{figure}
%     \centering
%     \includegraphics[width=\linewidth]{figures/blast_matrix_log10rho_log10p_pmag_Mach_speed_mu_dsgs_256x256.pdf}
%     \caption{Blast with $256\times 256$ elements of order 4 (i.e. $1024^2$ points).}
%     \label{fig:blast2}
% \end{figure}

\begin{figure}
    \centering
    \includegraphics[width=\linewidth]{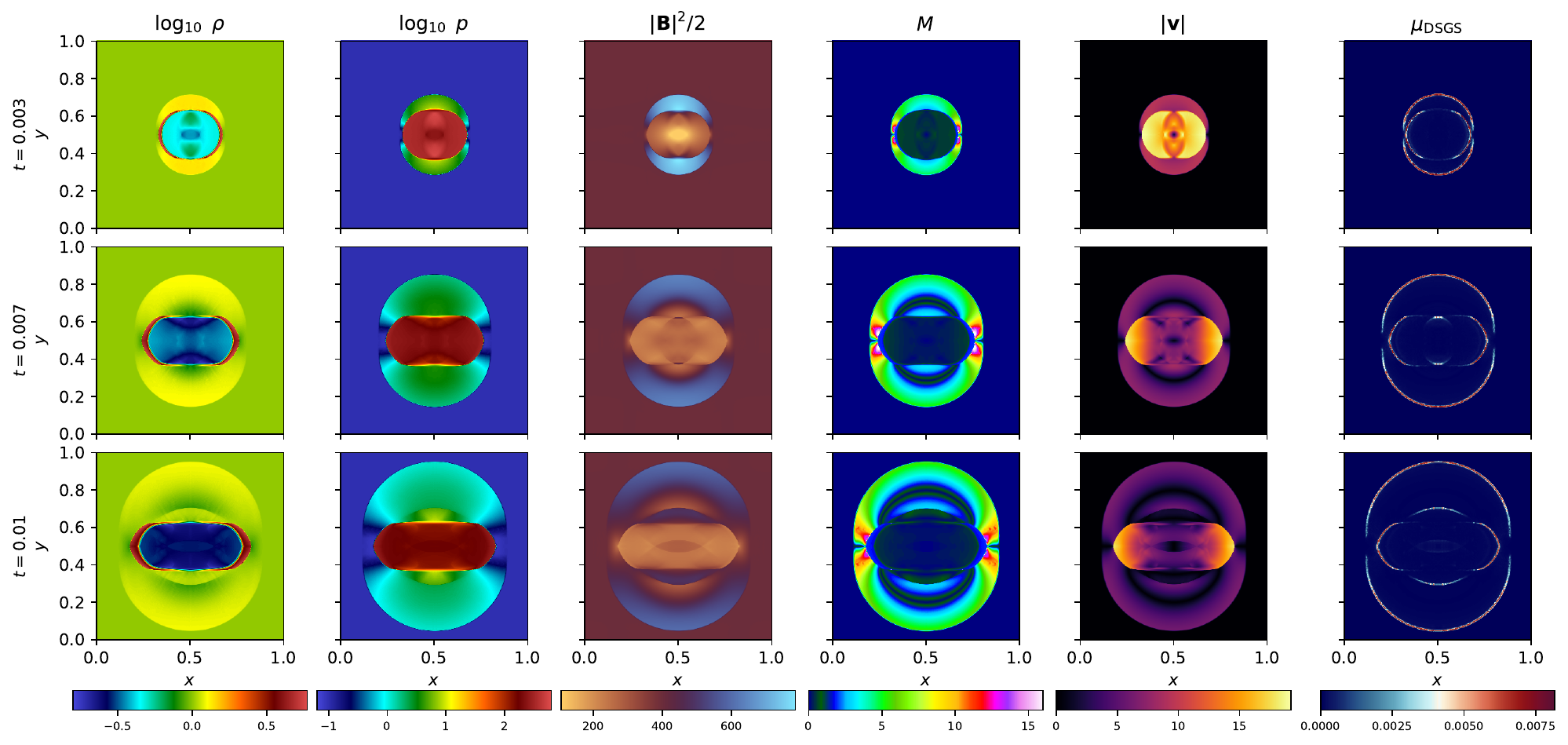}
    \caption{Blast with $512\times 512$ elements of order 4 (i.e. $2048\times 2048$ points).}
    \label{fig:blast2}
\end{figure}

\begin{figure}
    \centering
    \includegraphics[width=\linewidth]{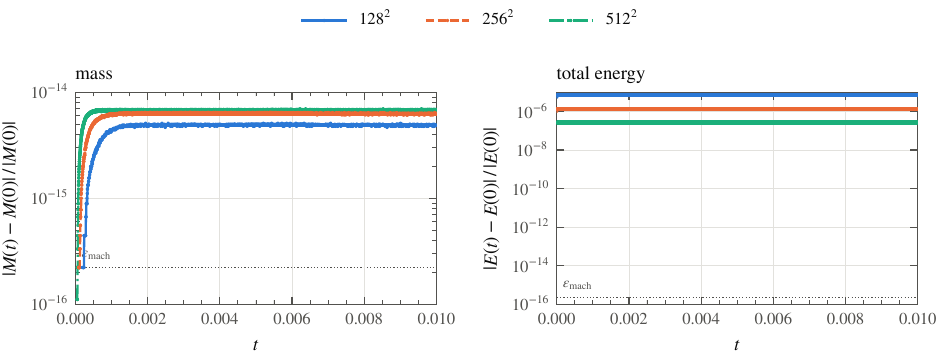}
    \caption{Mass and energy conservation for the blast solution using $128\times 128$, $256\times 256$, and $512\times 512$ elements of order 4, or $512\times 512$, $1024\times 1024$, $2048\times 2048$ points. 
    The strength of the blast at t=0 is such that the pressure within a certain number of elements becomes smaller than the threshold $\varepsilon_p = 10^{-7}$ that triggers the limiter. The strength of the jump is such that the non-conservative positivity limiter kicks in and adds energy to the system within the first step; from the second step, however, the limiter is no longer active and that is why the energy stays constant thereafter, offset by $O(10^{-6})$ by the limiter's action at the first step.}
    \label{fig:blast_conservation}
\end{figure}

Different quantities during the blast evolution are plotted for the $512^2$ and $2048^2$ grid points in, respectively Figures ~\ref{fig:blast1} and ~\ref{fig:blast2} for direct comparison against \cite{balsara1999staggered}. We also show the mass and energy conservation in Fig.~\ref{fig:blast_conservation}. This plot requires some extra analysis: unlike the other tests in this paper, we observe an instant jump of energy within the first time step. This is expected and not indicative of energy gain. If it were energy gain, this would continue to increase from the second step and beyond, but it does not. This particular behavior is triggered by the pressure limiter that kicks-in as soon as the pressure drops below the threshold $\varepsilon_p = 10^{-7}$. The reason why this happens in the blast problem and not others in this paper is the combined effect of the initially sharp pressure jump between $1,000$ in the core and $0.1$ outside of the disc together with the very small value of plasma $\beta = 2p/|\textbf{B}|^2 = 2.5\times10^{-4}$ in the disc's surroundings.
As the disc rapidly expands within the first time step, large Gibbs oscillations in the local total energy $E$ and $\textbf{B}$ form right by the shock; the oscillation--$\delta E$ and $\delta |\textbf{B}|$--are small compared to the total $E$ and $\textbf{B}$, but they are much larger than the local thermal energy $e_{\rm th} = p/(\gamma - 1)$.
If we account for these oscillations in the calculation of the thermodynamic energy
\begin{equation}
  \tilde e_{\rm th} = (E + \delta E) - \frac{1}{2}|\textbf{B} + \delta \textbf{B}|^2 - (K + \delta K) = e_{\textrm th} + \delta E - \delta K - {\textbf B}\cdot\delta {\textbf{B}} - \frac{1}{2}|\delta \textbf{B}|^2
\end{equation}
where $K$ is the kinetic energy and $\delta K$ its oscillation for non-zero $\delta \rho$, it can be estimated that $p=(\gamma - 1)e_{\rm th}$ will positive if and only if 
\begin{equation}
  e_{\rm th} > -\delta E + \delta K + {\textbf B}\cdot\delta{\textbf{B}} + \frac{1}{2}|\delta \textbf{B}|^2.
\end{equation}
If we bound each quantity by their magnitude, we find that pressure will be positive if 
\begin{equation}
  e_{\rm th} > |\delta E| + |\delta K| + |{\textbf B}||\delta{\textbf{B}}| + \frac{1}{2}|\delta \textbf{B}|^2,
\end{equation}
where the Cauchy-Schwarz inequality is $|\textbf{B}\cdot \delta \textbf{B}|\leq|\textbf{B}||\delta \textbf{B}|$. This is only a sufficient condition for pressure positivity preservation; pressure may still be positive for similar values of $\beta$ and $E$ if the discretization errors cancel out.

To understand how the specific combination of parameters affects the blast problem but not the others, we collect them all in Table~\ref{tab:beta}, where the Brio-Wu shock jump is as large as the blast but its $\beta$ is several orders of magnitude larger; the jump of $e_{\rm th}/E$ in the astrophysical jet is even greater but it's smoothed with a continuous ramp over $2h_e$ at the jet nozzle inflow and as the jet develops so that the Gibbs oscillation that form are not as large as those of the sharp blast. In other words, it is never one single parameter that is responsible for the negative pressure when that occurs, but a combination  of them all happening at once.

\subsubsection*{Zhang-Shu limiter \cite{zhang2010positivity}}
When activated, the limiter raises the negative quantity at hand to its mass-weighted element average. The mean pressure is derived from the element means of density, momentum, and hydrodynamic energy. When the mass weighted mean is also negative, then the negative quantity is raised to the negativity threshold's value (node floor) $\varepsilon_\rho$ or $\varepsilon_p$, which leads to a numerical energy injection to the system. Due to the characteristics of the blast problem, the energy increase at step zero shown in Fig.~\ref{fig:blast_conservation} is caused by this behavior. 
When active, the limiter is called after each Carpenter-Kennedy RK stages.
This is very similar to the DG mass-weighted limiter proposed by Blossey and Durran in \cite{blossey2008selective} for transport problems. Its pseudo-code is shown in Algorithm~\ref{alg:positivity}.

\begin{algorithm}[h]
\caption{Positivity limiter for 2D ideal GLM-MGD, applied after every stage of the time integrator}
\label{alg:positivity}
\begin{algorithmic}[1]
\State $E^{\mathrm{h}}_p \gets E_p - \tfrac12|\mathbf{B}_p|^2 - \tfrac12\psi_p^2$
       at every node \Comment{hydrodynamic energy; $\mathbf{B}$, $\psi$ never change}
\State $p_p \gets (\gamma-1)\big(E^{\mathrm{h}}_p - |\mathbf{m}_p|^2/(2\rho_p)\big)$
\State mark node $p$ bad if $\rho_p < \epsilon_\rho$ or $p_p < \epsilon_p$
\State \textbf{if} no node is bad \textbf{then return}
       \Comment{global count, MPI$\_$Allreduce}
\State $A_p \gets 0$ for every node \Comment{increments of $(\rho, \mathbf{m}, E)$}
\For{each element $\Omega_e$ holding a bad node}
  \State $w_p \gets \omega_i\,\omega_j\,J_p$ for $p \in \Omega_e$ \Comment{diagonal mass weights}
  \State $(\bar\rho, \bar{\mathbf{m}}, \bar E^{\mathrm{h}}) \gets
         \sum_p w_p\,(\rho_p, \mathbf{m}_p, E^{\mathrm{h}}_p) \big/ \sum_p w_p$
  \State $\bar p \gets (\gamma-1)\big(\bar E^{\mathrm{h}} - |\bar{\mathbf{m}}|^2/(2\bar\rho)\big)$
  \If{$\bar\rho \le \epsilon_\rho$ \textbf{or} $\bar p \le \epsilon_p$}
    \State leave $\Omega_e$ to the node floor (line~\ref{alg:pos:floor})
           \Comment{inadmissible mean}
    \State \textbf{continue}
  \EndIf
  \State $\theta_\rho \gets \min\!\big(1,\ (\bar\rho - \epsilon_\rho)/(\bar\rho - \min_p \rho_p)\big)$
         if $\min_p \rho_p < \epsilon_\rho$, else $1$
  \State $\tilde\rho_p \gets \bar\rho + \theta_\rho(\rho_p - \bar\rho)$
  \State $\theta_p \gets 1$
  \For{each node $p \in \Omega_e$ with $p(\tilde\rho_p, \mathbf{m}_p, E^{\mathrm{h}}_p) < \epsilon_p$}
    \State $t \gets$ smallest root in $[0,1]$ of
           $p\big(\bar q + t\,(\tilde q_p - \bar q)\big) = \epsilon_p$
           \Comment{quadratic in $t$}
    \State $\theta_p \gets \min(\theta_p, t)$
  \EndFor
  \For{each node $p \in \Omega_e$}
    \State $A_p \mathrel{+}= w_p\big((\theta_p\theta_\rho - 1)(\rho_p - \bar\rho),\
           (\theta_p - 1)(\mathbf{m}_p - \bar{\mathbf{m}}),\
           (\theta_p - 1)(E^{\mathrm{h}}_p - \bar E^{\mathrm{h}})\big)$
  \EndFor
\EndFor
\State assemble $A$ over shared nodes \Comment{direct stiffness summation, MPI}
\State $(\rho, \mathbf{m}, E)_p \gets (\rho, \mathbf{m}, E)_p + M^{-1}_p A_p$
       \Comment{conserves mass, momentum and energy}
\For{each node $p$ with $\rho_p < \epsilon_\rho$ or $p_p < \epsilon_p$}
     \label{alg:pos:floor} \Comment{node floor: \textbf{not} conservative}
  \State $\rho_p \gets \max(\rho_p, \epsilon_\rho)$;\
         $e^+ \gets \epsilon_p/(\gamma-1)$;\
         $k_p \gets |\mathbf{m}_p|^2/(2\rho_p)$
  \If{$E^{\mathrm{h}}_p - k_p \ge e^+$} \State \textbf{continue} \EndIf
  \If{$E^{\mathrm{h}}_p > e^+$ \textbf{and} $k_p > 0$}
    \State $\mathbf{m}_p \gets \mathbf{m}_p\sqrt{(E^{\mathrm{h}}_p - e^+)/k_p}$
           \Comment{kinetic energy to heat; $E$ unchanged}
  \Else
    \State $\mathbf{m}_p \gets 0$;\ $E_p \gets E_p + (e^+ - E^{\mathrm{h}}_p)$
           \Comment{energy added}
  \EndIf
\EndFor
\end{algorithmic}
\end{algorithm}

\begin{table*}[htbp]
  \caption{Plasma $\beta = 2p/|\mathbf{B}|^2$ and thermal energy fraction
           $e_{\mathrm{th}}/E$ of the initial conditions of the MGD test cases, with
           $e_{\mathrm{th}} = p/(\gamma - 1)$ and
           $E = e_{\mathrm{th}} + \tfrac12\rho|\mathbf{u}|^2 + \tfrac12|\mathbf{B}|^2$
           (Heaviside--Lorentz units). The columns give the minimum over the domain; the notes give the values elsewhere.}
  \label{tab:beta}
  \renewcommand{\arraystretch}{1.3}
  \begin{ruledtabular}
  \begin{tabular}{lccp{0.45\textwidth}}
    Case & $\beta$ & $e_{\mathrm{th}}/E$ & Notes \\
    \colrule
    Blast wave                     & $2.5\times10^{-4}$ & $6.3\times10^{-4}$ & disc's surrounding; inside the initial disc $\beta = 2.5$, $e_{\mathrm{th}}/E = 0.86$ \\
    Astrophysical jet       & $10^{-2}$          & $2.4\times10^{-2}$ & surrounding; the beam entering through the nozzle has $\beta = 10^{-2}$, $e_{\mathrm{th}}/E = 5.6\times10^{-6}$ \\
    Brio--Wu shock tube                & $0.13$             & $0.11$             & right state; left state $\beta = 1.28$, $e_{\mathrm{th}}/E = 0.56$ \\
    Circularly polarized Alfv\'en wave & $0.20$             & $0.23$             & uniform \\
    Rotor                          & $1.0$              & $0.11$             & $\beta$ uniform; $e_{\mathrm{th}}/E$ smallest at the edge of the spinning disc, $0.72$ in the disc's surrounding \\
    Flux emergence                     & $1$                & $0.95$             & at the centre of the field sheet ($\gamma = 1.05$); $\beta \to \infty$ and $e_{\mathrm{th}}/E \to 1$ away from it \\
    Orszag--Tang vortex                & $5/3$              & $0.43$             & domain totals $\beta = 10/3$, $e_{\mathrm{th}}/E = 0.57$ \\
    Shock--cloud, MGD letters          & $2.1$              & $0.50$             & smallest $\beta$ ahead of the shock and in the letters, where $e_{\mathrm{th}}/E = 0.76$; smallest $e_{\mathrm{th}}/E$ behind the shock, where $\beta = 50$ \\
    %Shock--cloud, round cloud          & $4.2$              & $1.3\times10^{-3}$ & in the cloud, which moves at $u = -15.27$; ahead of the shock outside the cloud $e_{\mathrm{th}}/E = 0.013$; behind it $\beta = 222$, $e_{\mathrm{th}}/E = 0.997$ \\
    Smooth vortex                      & $78$               & $0.54$             & in the vortex; far field $\beta \to \infty$, $e_{\mathrm{th}}/E = 0.60$ \\
    %Kelvin--Helmholtz instability      & $128$              & $0.85$             & $\beta$ uniform; $e_{\mathrm{th}}/E$ smallest in the dense layer \\
  \end{tabular}
  \end{ruledtabular}
\end{table*}

\subsection{Density-cloud--magnetosonic-shock interaction \cite{dai1998simple}}
\label{sec:cloud-shock}
The interaction of a magnetosonic shock with a region of dense gas in the shape of \textit{MHD} letters was designed by Dai and Woodward~\cite{dai1998simple}.
Dai and Woodward give the magnetic field in Gaussian units, where the magnetic pressure is $|\mathbf{B}|^2/8\pi$. In this paper the Heaviside--Lorentz units are used, leading to $|\mathbf{B}|^2/2$ instead.
The initial condition is defined such that the gas ahead of and after the shock has the two states:
\begin{equation}
\text{pre-shock:}\quad (\rho, p, u, v, w, B_x, B_y, B_z)_{\mathrm{pre}} =
\Bigl(1,\ 1,\ 0,\ 0,\ 0,\ \tfrac{2}{\sqrt{4\pi}},\ \tfrac{2}{\sqrt{4\pi}},\ \tfrac{2}{\sqrt{4\pi}}\Bigr),
\end{equation}
\begin{equation}
\begin{aligned}
\text{post-shock:}\quad (\rho, p, u, v, w, B_x, B_y, B_z)_{\mathrm{post}} = \Bigl(&3.91109,\ 253.724,\ 13.8388,\ -0.0500186,\ -0.0500186,\\
&\tfrac{2}{\sqrt{4\pi}},\ \tfrac{7.84323}{\sqrt{4\pi}},\ \tfrac{7.84323}{\sqrt{4\pi}}\Bigr).
\end{aligned}
\end{equation}
The ratio of specific heats for this problem is $\gamma = 5/3$. 
The two states above satisfy the Rankine--Hugoniot conditions, which lead to the formation of a single fast shock. It starts at $x_{\rm shock} = 0.2$ and moves rightwards with $s = 18.59$ where 
\begin{equation}
\label{eq:shock_speed}
  s = \frac{\rho_{\mathrm{post}}\,u_{\mathrm{post}} - \rho_{\mathrm{pre}}\,u_{\mathrm{pre}}}
           {\rho_{\mathrm{post}} - \rho_{\mathrm{pre}}}.
\end{equation}

The fast Mach number of the gas ahead of the shock is 12 in the shock's frame of reference, whereas it is 0.45 in the gas behind it. The domain is $\Omega=[0,2]\times[0, 1.5]$ and the flow is simulated for $t\in[0,0.105]$. The \textit{MHD} cloud region is 50 times more dense than its surrounding. The dense letters are initially contained in $\Omega_L \subset [0,2]\times[0,1.5]$, where they lie between $y = 0.5746$ and $y = 0.9697$ for $0.2432 \le x \le 0.7850$ (M), $0.8142 \le x \le 1.2632$ (H) and $1.2839 \le x \le 1.6796$ (D).
They are defined by the signed distance function
\begin{equation}
  d_L(\mathbf{x}) =
  \begin{cases}
    \phantom{-}\operatorname{dist}(\mathbf{x}, \partial\Omega_L), & \mathbf{x} \in \Omega_L,\\
    -\operatorname{dist}(\mathbf{x}, \partial\Omega_L), & \mathbf{x} \notin \Omega_L,
  \end{cases}
\end{equation}
independently of the mesh and of the polynomial order, where $\operatorname{dist}(\mathbf{x}, \partial\Omega_L)$ is the distance from $\mathbf{x}$
to the nearest point of the letters' outlines.  
For a smooth transition from low to high density, the edges of the letters and the initial shock are spread over a width $\delta_{\rm smooth}$ with the $C^2$-smooth ramp
\begin{equation}
  H_\delta{\rm smooth}(d_L) = S\bigl(\xi(d_L)\bigr), \qquad
  \xi(d_L) = \min\!\left(\max\!\left(\frac{d_L}{\delta_{\rm smooth}} + \frac{1}{2},\, 0\right),\, 1\right), \qquad
  S(\xi) = 6\xi^5 - 15\xi^4 + 10\xi^3,
\end{equation}
where $S$ rises from $S(0)=0$ to $S(1)=1$ with its first and second derivatives vanishing at both ends of $\xi$, so $H_{\delta_{\rm smooth}}$ is exactly $0$ for $d \le -\delta_{\rm smooth}/2$ and exactly $1$ for $d \ge \delta_{\rm smooth}/2$.

Across each smoothed edge, the initial state is a weighted average of the inner and outer states with weights 
\begin{equation}
  a(\mathbf{x}) = H_{\delta{\rm smooth}}\big(d_L(\mathbf{x})\big),
  \qquad
  b(\mathbf{x}) = H_{\delta{\rm smooth}}(x_{\rm shock} - x).
\end{equation}
The weighted average is taken for the primitive variables $\mathbf{V} = (\rho, p, u, v, w, B_x, B_y, B_z)$.
The pre-shock pressure, velocity and magnetic field are used inside the letters, whereas  the densities differ. With the letters density $\rho_{\rm cloud} = 50$, we define the pre-shock state in the letters as:
\begin{equation}
  \mathbf{V}_0(\mathbf{x}) = \mathbf{V}_{\mathrm{pre}}
  \quad\text{except}\quad
  \rho_0(\mathbf{x}) = \big(1 - a(\mathbf{x})\big)\,\rho_{\mathrm{pre}} + a(\mathbf{x})\,\rho_{\rm cloud}.
\end{equation}

\begin{figure}
    \centering
    \includegraphics[width=\linewidth]{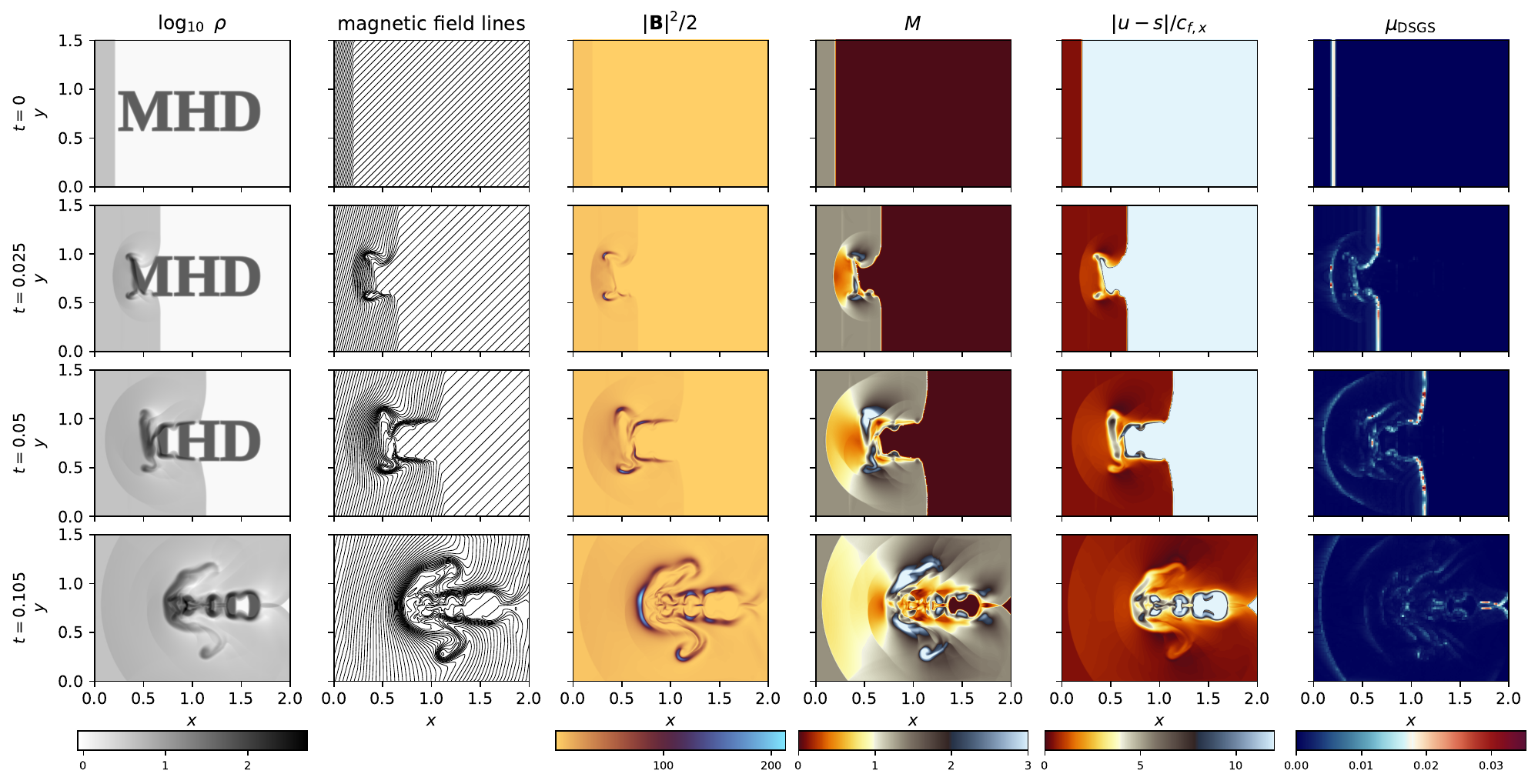}
    \caption{Time evolution of the Dai and Woodward's MHD--word version \cite{dai1998simple} of the magnetosonic--dense-cloud interaction. The simulation was run with $128\times 96$ elements of order 4. The column $ |u - s|/c_{f,x}$ is the fast Mach number in the frame of the incident shock, where $c_{f,x}$ is the fast speed along $x$ whereas $M=|\textbf{u}|/c$ for $c=\sqrt{\gamma p/\rho}$. At $t = 0$ it is 12 ahead of the shock and 0.45 behind it. The test assesses how robust the model is when a shock hits a sharp density discontinuity, displaces it and mixes it with the surrounding gas.}
    \label{fig:shockCloud}
\end{figure}

The post-shock state is then blended in across the shock:
\begin{equation}
  \mathbf{V}(\mathbf{x}, 0) = \big(1 - b(\mathbf{x})\big)\,\mathbf{V}_0(\mathbf{x})
     + b(\mathbf{x})\,\mathbf{V}_{\mathrm{post}}, 
\end{equation}
For a mesh of $128\times 96$ elements, $\delta_{\rm smooth} = 1.5/64$ was used. Figure~\ref{fig:shockCloud} shows the evolution of the interaction and shock dynamics by showing density, field lines, magnetic pressure, Mach number $M$ and fast Mach number $M_{f,s}=|u-s|/c_{f,x}$ in the system of reference of the incident shock for direct comparison against the original results by Dai and Woodward \cite{dai1998simple}. Simulated with the same effective resolution, the results show qualitative agreement against those by  \cite{dai1998simple}. The last column of the figure shows the localized structure (and small value) of the \dsgs coefficient.

\subsubsection*{Boundary conditions}
The domain is open everywhere. The hypersonic nature of the problem is such that outflow boundaries require no imposition of boundary values (e.g. \cite{Thompson1987}). The inflow is also hypersonic, but imposing velocity by a Dirichlet condition is not possible in this case because not all waves are incoming for an MGD system that includes the GLM term $\psi$ \cite{derigs2018ideal}. 
All four sides of the domain are open. The far-field state is the undisturbed solution: the planar fast shock moving at speed $s$ \eqref{eq:shock_speed} so that
\begin{equation}
  \mathbf{q}_\infty(x,t) =
  \begin{cases}
    \mathbf{q}_{\mathrm{post}}, & x < x_{\rm shock} + s\,t,\\[2pt]
    \mathbf{q}_{\mathrm{pre}},  & x \ge x_{\rm shock} + s\,t.
  \end{cases}
\end{equation}
This state is only exact on the boundaries until the waves generated by the clouds reach them.

Let $\mathbf{n}$ be the outward unit normal of a boundary side, and let
\begin{equation}
  \mathbf{A}_n(\mathbf{q}_\infty)
  = \frac{\partial(\boldsymbol F_1(\qq) n_x+\boldsymbol F_2(\qq) n_y)}{\partial \mathbf{q}}
    \bigg|_{\mathbf{q}_\infty}
  = \mathbf{R}\,\boldsymbol{\Lambda}\,\mathbf{R}^{-1}
\end{equation}
be the Jacobian of the normal GLM-MGD flux at the far-field state~\cite{RoeBalsara1996, dedner2002hyperbolic}. Its real eigenvalues are
$\lambda \in \{u_n,\; u_n \pm c_a,\; u_n \pm c_s,\; u_n \pm c_f,\; \pm c_h\}$,
with $u_n = \mathbf{u}\cdot\mathbf{n}$, Alfv\'en, slow and fast speeds
$c_a$, $c_s$, $c_f$ along $\mathbf{n}$, and the divergence-cleaning speed $c_h$.

The boundary state is built from the characteristic decomposition of the
deviation from the far field~\cite{Hedstrom1979,Thompson1987,leveque2002finite}. Waves that leave the domain ($\lambda_k>0$) keep their interior value; waves that enter ($\lambda_k\le 0$) take the far-field value~\cite{Kreiss1970}:
\begin{equation}
  \mathbf{q}_b = \mathbf{q}_\infty + \boldsymbol{\Pi}\,(\mathbf{q} - \mathbf{q}_\infty),
  \qquad
  \boldsymbol{\Pi} = \mathbf{R}\,\mathrm{diag}\big(H(\lambda_1),\dots,H(\lambda_9)\big)\,\mathbf{R}^{-1},
  \label{eq:charbc}
\end{equation}
where $H$ is the Heaviside function, with $H(0)=0$. The values of $\mathbf{R}, \lambda_k$ and $\boldsymbol{\Pi}$ are evaluated based on the free-stream state $\mathbf{q}_\infty$ once and frozen rather than re-evaluated for every new state $\mathbf{q}$. 
The far-field $\mathbf{q}_\infty$ on the boundaries behind the shock (i.e. on the left of the rightward-moving shock) is $\mathbf{q}_{\mathrm{post}}$ whereas it is $\mathbf{q}_{\mathrm{pre}}$ on those ahead of it, until the shock reaches them. The shock splits the top and bottom boundaries as it moves. The value $\mathbf{q}_b$ is imposed strongly at the boundary
nodes at every stage of the time integrator. The boundary nodes at a small distance $\delta$ from the shock are left open, but $\psi$ is set to zero nonetheless.

Notice that this approach of linearizing the Jacobian $\mathbf{A}_n$ around a frozen initial free-stream state (i.e. pre- and post-shock state) is only acceptable when the outflow is similar to the free-stream. When more complex waves interact with each other at the outflow, $\mathbf{R}$, $\lambda_k$ and $\boldsymbol{\Pi}$ should be recomputed at every step based on the local state $\mathbf{q}$. 

Eq.~\eqref{eq:charbc} contains the two limiting cases:
\begin{itemize}
  \item At a super-fast inflow ($-u_n > c_f$) no MGD wave leaves the domain,
        and the whole state is prescribed, $\mathbf{q}_b = \mathbf{q}_\infty$.
        The only exception is the outgoing GLM wave with speed $c_h>|u_n|$.
  \item At a super-fast outflow ($u_n > c_f$) every MGD wave leaves the domain,
        and nothing is prescribed, $\mathbf{q}_b = \mathbf{q}$.
\end{itemize}
Because the condition is linear about $\mathbf{q}_\infty$, a strong wave
leaving the domain, such as the bow shock, passes through it only approximately.

Where the incident shock meets the top and bottom boundaries, the computed
shock is spread over a few elements, and the far-field state is not defined
there. Within the band
\begin{equation}
  |x - x_{\rm shock} - s\,t| < \delta, \qquad \delta = 2h + \delta_{\rm smooth},
\end{equation}
where $h$ is the element size and $\delta_{\rm smooth}$ is the width over which the initial discontinuities are smoothed, only $\psi_b = 0$ is imposed. The remaining variables are left free (do-nothing condition).

\subsection{Astrophysical jet at Mach 800}
It is well known how challenging it is to simulate MGD jets at very large Mach numbers in a magnetic field \cite{wu2015high, wu2017physical, balsara2012self}. %It is particularly challenging due to the possible negative pressure as a consequence of a very small internal energy compared to the enormous kinetic energy as already mentioned in Section~\ref{sec:blast}.
The Mach 800 astrophysical jet by Balsara \cite{balsara2012self} is simulated to assess the effectiveness of the proposed shock capturing model in these extreme (thermo)dynamic conditions where shock waves, shear, and interface instabilities coexist. Wu and Shu used this problem to justify the need for their positivity-preserving DG discretization \cite{wu2018provably}; here, we demonstrate, against common preconception, that also high-order continuous Galerkin (CGSEM) can be used if embedded with a suitable shock capturing scheme and a positivity preserving limiter such as Zhang-Shu's \cite{zhang2010positivity}.

A beam ten times more dense than its surroundings is injected at Mach 800 into a still, strongly magnetized fluid with $\gamma=1.4$ in $\Omega = [0.0,\,0.5]\times[0,\,1.5]$ with reflecting boundary along $x=0.0$ \cite{wu2018provably}. The jet expands for $t \in [0,\,0.002]$.
The initial conditions are:
\begin{equation}
  \rho = 0.1\gamma, \qquad \mathbf{u} = (u, v, w) = \mathbf{0}, \qquad p = 1, \qquad
  \mathbf{B} = (0,\, B_a,\, 0), \qquad B_a = \sqrt{200}, \qquad \psi = 0,
  \label{eq:jet-ambient}
\end{equation}
\begin{equation}
  E = \frac{p}{\gamma - 1} + \frac{1}{2}\rho|\mathbf{u}|^2 + \frac{1}{2}|\mathbf{B}|^2
    = \frac{p}{\gamma - 1} + \frac{B_a^2}{2}.
\end{equation}
The jet enters through the nozzle from the bottom edge along $\{y = 0,\ |x| \le x_0\}$, $x_0 = 0.05$, with
\begin{equation}
  \rho_{\rm jet} = \gamma, \qquad \mathbf{u}_{\rm jet} = (0,\, u_{\rm jet},\, 0), \qquad u_{\rm jet} = 800, \qquad p_{\rm jet} = 1, \qquad \mathbf{B}_{\rm jet} = (0,\, B_a,\, 0), \qquad \psi_{\rm jet} = 0.
  \label{eq:jet-beam}
\end{equation}
In this problem the value of $c_h$ is taken as $c_h = u_{\rm jet}+c_{\rm f,jet}\approx 812$ instead of the ambient value calculated with \eqref{eq:ch} for the initial still environment. 

On the nozzle, the primitive variables $\mathbf{V} = (\rho, \mathbf{u}, p, \mathbf{B})$ are
\begin{equation}
  \mathbf{V}(x, 0, t) = \varphi\,\mathbf{V}_{\rm jet} + (1 - \varphi)\,\mathbf{V}_a, \qquad
  \varphi(x, t) = \bigl[1 - S\bigl(\xi(x)\bigr)\bigr]\,S\bigl(\min(t/\tau,\,1)\bigr),
\end{equation}
where $\mathbf{V}_a$ and $\mathbf{V}_{\rm jet}$ are the ambient state~(\ref{eq:jet-ambient}) and, respectively, the jet state~(\ref{eq:jet-beam}), $S$ is the smoothing ramp to prevent the initial strong jump and is defined as 
\begin{equation}
  S(\xi)=\begin{cases}
    0, & \xi\le 0,\\
    \xi^{3}\,(10-15\,\xi+6\,\xi^{2}), & 0<\xi<1,\\
    1, & \xi\ge 1,
  \end{cases}
  \label{eq:ramp}
\end{equation}
with $\xi(x) = \min\bigl(\max\bigl((|x| - x_0 + h)/(2h),\,0\bigr),\,1\bigr)$, and $\tau = 2h/u_{\rm jet}$ for the smallest element size $h$.
%%%%

\begin{figure}
    \centering
    \includegraphics[width=\linewidth]{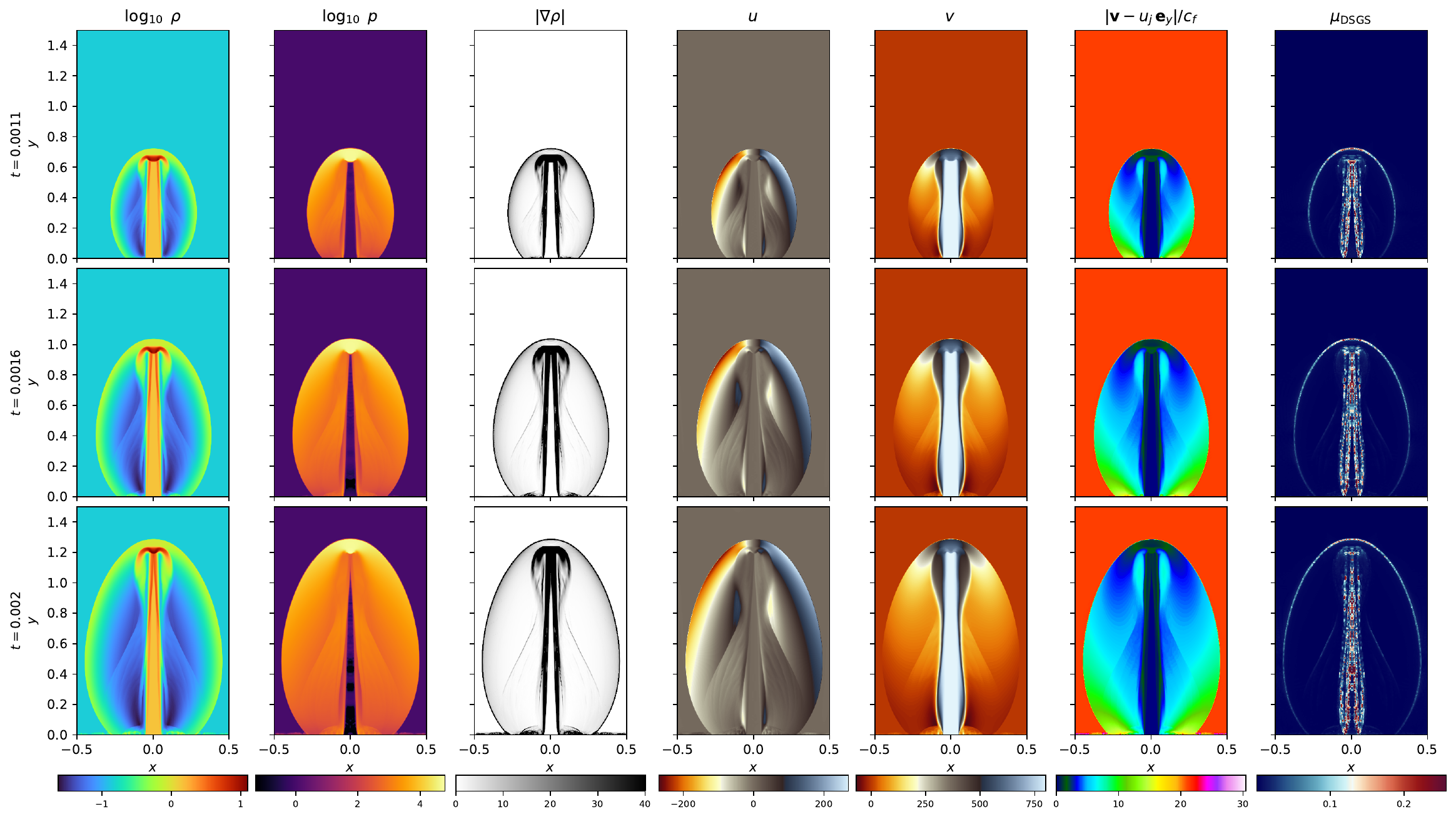}
    \caption{Evolution (rows are time levels) of astrophysical jet at $M = |\mathbf{u}|/c = 800$ with $c = \sqrt{\gamma p/\rho}$, and fast-wave Mach $M_f = |\mathbf{u}|/c_f=66.7$ on a grid with $160\times 480$ elements of order 4 (i.e. $640\times 1920$ points). $M_{\rm f,axial}=|\mathbf{u} - v\,\mathbf{n}_y|/c_f$ is the fast Mach number in the frame moving with the beam with axial velocity component $v = 800$, where $c_f = \sqrt{(\gamma p + |\mathbf{B}|^2)/\rho}$ is the fast speed. In the injected beam the sonic Mach number $M = 800$ whereas $M_{\rm f,axial} = 0$. Following Wu and Shu \cite{wu2018provably}, we only simulated half of the domain.}
    \label{fig:astrojet}
\end{figure}
\begin{figure}
    \centering
    \includegraphics[width=\linewidth]{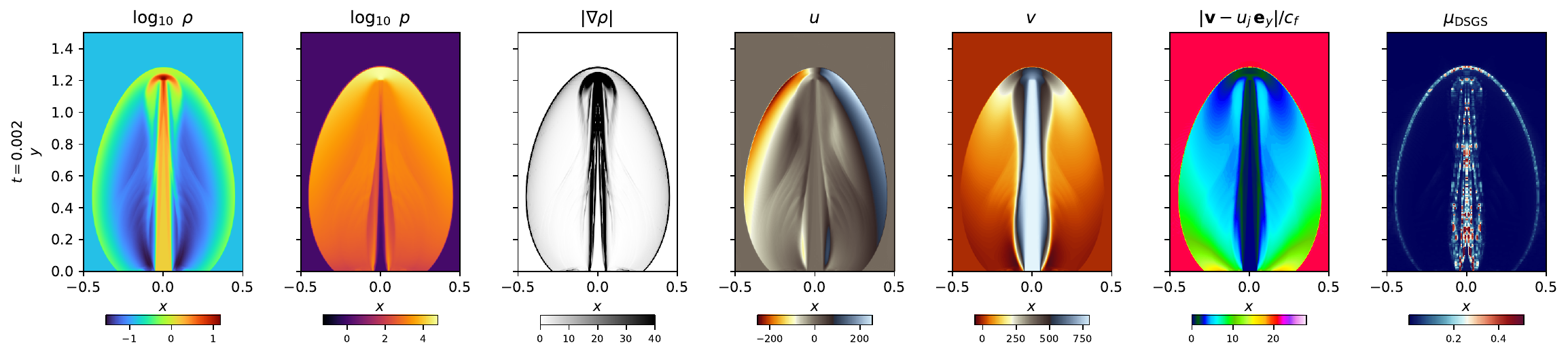}
    \caption{Like Fig.~\ref{fig:astrojet} but using $80\times 240$ elements of order 4 (i.e. $320\times 960$ points).}
    \label{fig:astrojet2}
\end{figure}

The results shown in Figures~\ref{fig:astrojet} and ~\ref{fig:astrojet2} agree with those by Wu and Shu \cite{wu2018provably}, who also computed the symmetric jet in only half of the domain for the jet's symmetry. The value of \dsgs is clearly localized to capture strong gradients, including those within the jet core. Our results show that the shock's front is correctly reaching $y=1.3$ at final time $t=0.002$ as expected from the literature, and the sheared features visible in the jet configuration (i) of \cite{wu2018provably} are also captured.

%%%%%%SM
\begin{remark}[Element-based normalization of the jet residual.]
    \label{rmk:astrojetElem}
    We discovered that the jet's pressure positivity preservation is sensitive to the choice of the normalization domain $\Omega$ in Eq.~\eqref{eq:mures}. Whether the residual is normalized over the full domain $\Omega $ or element-by-element over $\Omega_e$ has been shown to control the numerical stability of the jet. For this reason, while not necessary for other cases, we re-ran all problems using this normalization with no measurable difference in the results.
    The reason is related to the pressure's negative value triggered by the difference between the thermal and total energy of the jet; this is the same reason why the blast of Section~\ref{sec:blast} blows up at the first time step if a limiter is not immediately applied. In the case of the blast, the initial pressure jump is sufficient to trigger a negative value and hence blow up the simulation; if treated by the limiter at the first step, the blow up is avoided and \dsgs handles the shock at later times.
    The jet, on the other hand, has a much larger density jump between its core and surroundings than the blast does. 
    The initial ramp to smoothen the jump prevents the jet from blowing up during the first time step, before either \dsgs or the limiter have kicked in. As the jet expands, the limiter and \dsgs act together, but the amount of diffusion becomes smaller than necessary if the residual normalization is done over $\Omega$. The problem is resolved by normalizing in an element-by-element fashion in $\Omega_e$. While this was found to be an issue only for this jet (the most stringent of all problems), it is worth keeping this in mind for future simulations of more complex dynamics (e.g. star formation, solar flares, etc.).
\end{remark}

\begin{table*}[htbp]
  \caption{The two mechanisms that keep the solution stable and positive: the DynSGS viscosity of Eqs.~\eqref{eq:mures}-\eqref{eq:mu} and the positivity limiter of Algorithm~\ref{alg:positivity}.}
  \label{tab:dsgs-vs-limiter}
  \renewcommand{\arraystretch}{1.6}
  \begin{ruledtabular}
  \begin{tabular}{lp{0.38\textwidth}p{0.38\textwidth}}
     & \dsgs viscosity & Positivity limiter \\
    \colrule
    Purpose
      & Damp the oscillations that form at shocks and steep gradients.
      & Keep $\rho \ge \epsilon_\rho$ and $p \ge \epsilon_p$ at every node. \\
    What it is
      & A term of the equations--$\nabla\cdot(\mu_{dsgs}\nabla\mathbf{q})$--whose coefficient is calculated at the beginning of each time-step and kept constant during the RK stages.
      & A correction of the solution after each Runge--Kutta stage. \\
    Acts on
      & Every conserved variable is switched on for: $\rho$, $\rho\mathbf{u}$, $E$, $\mathbf{B}$, and $\psi$.
      & $\rho$, $\rho\mathbf{u}$ and $E - |\mathbf{B}|^2/2 - \psi^2/2$. \\
    Where
      & Wherever the residual is large; $\mu$ is zero or small elsewhere.
      & Only in elements that hold a node with $\rho < \epsilon_\rho$ or $p < \epsilon_p$. \\
    How
      & Spreads steep gradients over a few elements, gradually, over several time steps.
      & Moves the nodal values of the element toward the element mean until they are admissible (i.e. the element mean is greater than a pre-defined threshold), at once. \\
    Conservation
      & Always conserves mass, momentum and energy.
      & Conserves them when the element mean is admissible; otherwise it floors the nodes, which adds mass or energy. \\
    Effect on the cause
      & Removes it: the oscillation itself is damped.
      & None: the oscillation remains and can produce the same violation at the next stage. \\
    Limit
      & Needs time to act, so it cannot treat the first step of a sharp initial jump.
      & Guarantees positivity at each stage, not a stable or accurate solution. \\
  \end{tabular}
  \end{ruledtabular}
\end{table*}

%%=============================================================================
\subsection{Flux Emergence in the Solar Atmosphere \cite{son2025comparative}}
\begin{figure}
    \centering
    \includegraphics[width=\linewidth]{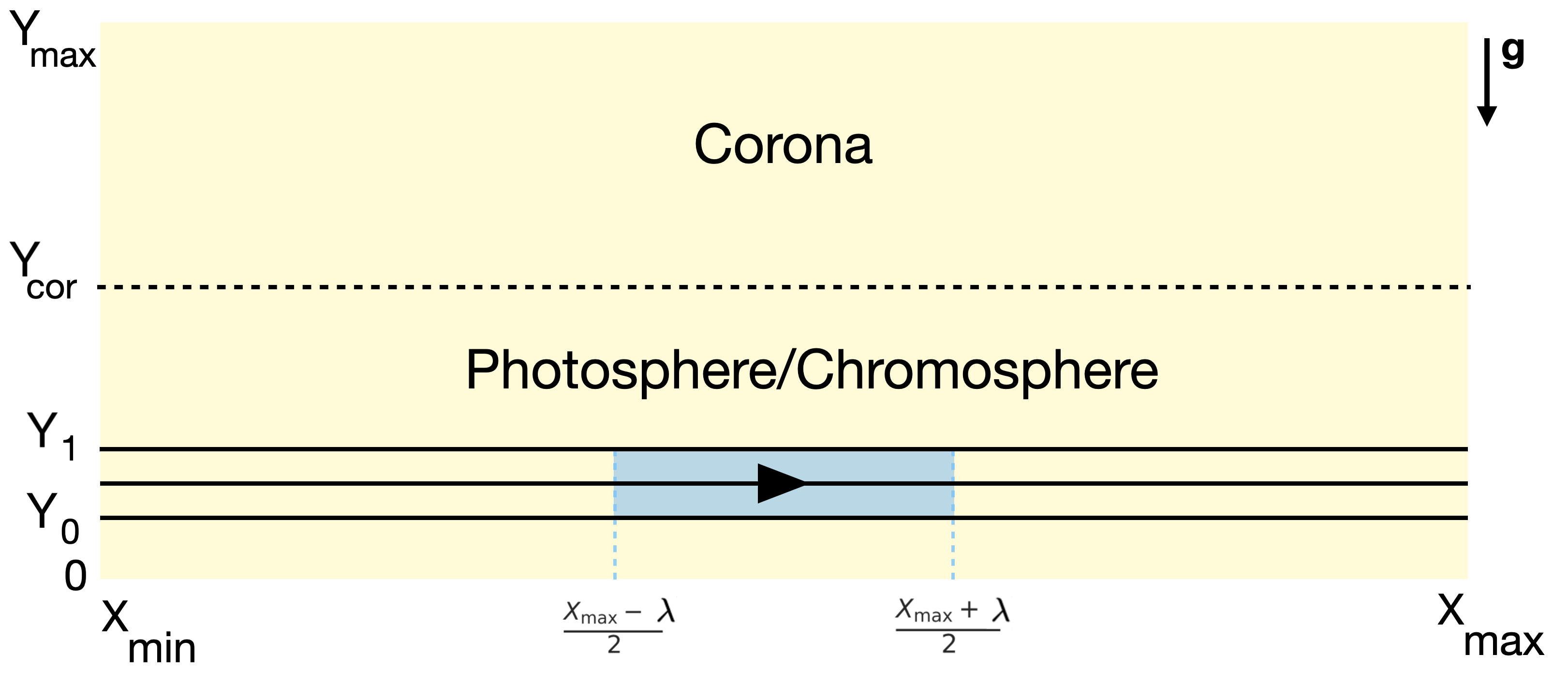}
    \caption{Schematic of the initial magnetic flux configuration. 
    The horizontal velocity perturbation to trigger the Parker instability is introduced in $(x_{\max} - \lambda)/2 < x < (x_{\max} + \lambda)/2, y_0 < y < y_1$, with $\lambda = 20H_0$ the perturbation wavelength, $H_0$ the pressure scale height (see Table~\ref{tab:Sun-units}) and $x_{\max} = 80H_0, y_{\max} = 35H_0$. Adapted from \cite{son2025comparative}.}
    \label{fig:Sun}
\end{figure}

The Sun's initial magnetic flux configuration described in \cite{son2025comparative} after \cite{shibata1989two} is shown in Fig.~\ref{fig:Sun} in the domain $\Omega=[0,x_{\max}]\times[0,y_{\max}]=[0,80H_0]\times[0,35H_0]$, where $H_0$ is the pressure scale height and has a value of 1 in the code.

The initial atmospheric state is in hydromagneto-static equilibrium such that the magnetic pressure gradient, gas pressure gradient and gravity are stratified and vertically balanced such that 
\begin{equation}
\label{eq:hystatic}
  \frac{d}{dy}\left(p+\frac{1}{2}B_x^2\right) = -\rho\, g_0,
  \qquad \rho=\gamma p/T
\end{equation}
where $g_0$ is the acceleration of gravity acting along the vertical direction. Eq.~\eqref{eq:hystatic} is integrated on a uniform grid of spacing $10^{-4}H_0$ and interpolated linearly at the LGL nodes from $p(0)=1/\gamma$ and with the initial temperature
\begin{equation}
  T(y) = T_0 + \frac{T_{\rm cor}-T_0}{2}\left[\tanh\!\left(\frac{y-y_{\rm cor}}{w_{\rm tr}}\right)+1\right],
  \qquad T_{\rm cor}=25\,T_0,\quad y_{\rm cor}=18\,H_0,\quad w_{\rm tr}=0.6\,H_0,
\end{equation}
where $w_{\rm tr}=0.6\,H_0$ is the transition zone where the temperature rises from the chromospheric $T_0$ to the coronal $25 T_0$.
A horizontal magnetic field $\mathbf{B}=(B_x(y),0,0)$ is embedded in the cool layer between $y_0=4H_0$ and $y_1=8H_0$:
\begin{equation}
  B_x(y) = \left[\frac{2\,p(y)\,f(y)}{\beta_*}\right]^{1/2},\qquad
  f(y) = \frac{1}{4}\left[1+\tanh\!\left(\frac{y-y_0}{w_0}\right)\right]\left[1-\tanh\!\left(\frac{y-y_1}{w_1}\right)\right],
\end{equation}
with $w_0=w_1=0.5H_0$, so that the plasma beta is $\beta(y)=\beta_*/f(y)$ and $\beta_*$ is its value at the center of the sheet. We assume $\beta_*=1$ as in \cite{shibata1989two} because the value is not provided by Son et al. \cite{son2025comparative}.
%-
The equations are solved in Heaviside--Lorentz units, so that the magnetic pressure is $|\mathbf{B}|^2/2$. All quantities in this problem are normalized by the units reported in Table~\ref{tab:Sun-units}, where $c_0=c(T_0)$ is the adiabatic sound speed at $T_0$, with $T_0$ and $\rho_0$ the temperature and density at $y=0$ (the $0$ subscript elsewhere does not mean $y=0$ unless explicitly specified). In normalized units, $\rho_0=T_0=c_0=H_0=1$ (hence $\tau_0=1$, $p_0=1$ and $g_0=1/\gamma$);
the initial state then satisfies $p(0)=1/\gamma$. The Parker instability is triggered by the horizontal velocity perturbation inside the magnetic sheet over one wavelength centered in the domain and is defined as:
\begin{equation}
  u(x,y) =
  \begin{cases}
    A\,c_0\, f(y)\,\sin\!\left[\dfrac{2\pi\,(x-x_{\max}/2)}{\lambda}\right], & |x-x_{\max}/2|<\lambda/2,\\[1ex]
    0, & \text{otherwise},
  \end{cases}
  \qquad A=0.05,\quad \lambda=20\,H_0,
\end{equation}
where $v=w=0$, $B_y=B_z=0$, $\psi=0$, $\rho=\rho_{\rm ref}$, $p=p_{\rm ref}$, $B_x=B_{x,{\rm ref}}$ and $E=p/(\gamma-1)+\rho u^2/2+B_x^2/2$.
The solution is advanced with $\Delta t=5\times10^{-3}\tau_0$ up to
$t=51\tau_0$.

To prevent vertically propagating gravity waves from reflecting at the top solid boundary, a Rayleigh sponge layer of thickness $y_{\rm max} - y_{s}$ is added where every field is relaxed toward the balanced reference state $\boldsymbol{q}_{\rm ref}$ between the sponge's base $y_{s}$ and the domain's top $y_{\rm max}$ by means of the function
\begin{equation}
\label{eq:sponge}
  \sigma(y) =
  \begin{cases}
    0, & y \le y_s, \\[1ex]
    \sigma_{\max}\,\sin^2\!\left[\dfrac{\pi}{2}\,\dfrac{y - y_s}{y_{\rm max} - y_s}\right], & y > y_s,
  \end{cases}
  \qquad y_s = 30\,H_0,\quad y_{\rm max} = 35\,H_0,\quad \sigma_{\max} = 2\,\tau_0^{-1},
\end{equation}
with $\tau_0 = H_0/c_0$. The background reference state is  $\mathbf{q}_{\rm ref}(y)=(\rho_{\rm ref},0,0,0,E_{\rm ref},B_{x,{\rm ref}},0,0,0)^{\rm T}$, with $E_{\rm ref}=p_{\rm ref}/(\gamma-1)+B_{x,{\rm ref}}^2/2$, towards which the sponge layer (\ref{eq:sponge}) relaxes the solution.  Free-slip is imposed on the domain top lid and bottom surface, with $B_y=0$ applied at the bottom boundary only. Periodic $x$-boundaries are imposed.

\dsgs is applied to the perturbation quantities as well. This is the only problem affected by gravity that is described in this paper, and it does not require the imposition of the limiter to preserve pressure positivity.

The source vector of Eq.~\eqref{eq:mhd} is modified to include gravity, the well-balancing correction, the GLM damping and the sponge:
\begin{equation}
  \boldsymbol{S} =
  \begin{bmatrix}
    0 \\
    0 \\
    -\rho\, g_0 - \varepsilon^{\rm wb}(y) \\
    0 \\
    \rho\,\boldsymbol{u}\cdot\boldsymbol{g} \\
    0 \\
    0 \\
    0 \\
    -\dfrac{\alpha_p\, c_h}{\Delta h}\,\psi
  \end{bmatrix}
  - \sigma(y)\,\big(\boldsymbol{q} - \boldsymbol{q}_{\rm ref}\big),
  \label{eq:S_fluxemergence}
\end{equation}
where $\varepsilon^{\rm wb}(y) = -[\partial_y(p_{\rm ref} + B^2_{\rm ref}/2)]|_{\rm LGL} - \rho_{\rm ref} g_0$ is the vertical momentum balance of the initial state where $\partial_y$ is the derivative with respect to $y$. Notice that this term is zero by definition in continuous space, but non-zero (albeit small) in discrete space due to the error of the exponential pressure approximated on a non-exponentially distributed vertical grid. The other quantities are gravity $\boldsymbol{g} = (0,~-g_0,~0)$, so that $\rho\, g_y = -\rho g_0$ and $\rho\,\boldsymbol{u}\cdot\boldsymbol{g} = -\rho v g_0$, with $g_0 = 1/\gamma$ and $\gamma = 1.05$
in units of $H_0$, $c_0$ and $\rho_0$ (i.e.\ $g_0 = c_0^2/(\gamma H_0)$).

Dedner's hyperbolic--parabolic cleaning parameter $\psi$ is damped at the rate $c_h^2/c_p^2$, parametrized by the dimensionless $\alpha_p = \Delta h\, c_h / c_p^2$ such that:
\begin{equation}
  \frac{c_h^2}{c_p^2} = \frac{\alpha_p\, c_h}{\Delta h}, \qquad \alpha_p = 0.2,
\end{equation}
where $\Delta h$ is the smallest LGL nodal spacing of the mesh. The cleaning
speed $c_h$ is the maximum wave speed of the initial condition, held constant in time to the initial value computed with \eqref{eq:ch}.

%A standard approach to preserve a numerically magneto-hydrostatic balance is to subtract the initially balanced background density and pressure state from the vertical momentum equation \cite{shibata1989two, leake2010tests}. %The issue is due to the fact that the LGL interpolant of the magnetostatic initial state $\boldsymbol{q}_{\rm ref}$ is not an exact discrete equilibrium due to numerical truncation when representing the derivative of an exponential pressure on a non-exponential set of nodes. 
For this problem only, the viscous flux in Eq.~\eqref{eq:stabilized} is expressed with respect to the departure from the background magnetostatic reference state $\boldsymbol q_{\rm ref}$ and scaled by $\rho_{\rm ref}$ as follows:
\begin{equation}
  \boldsymbol F^{v}_{\mathrm{ivar}} =
  \begin{cases}
    \mu|_e\,\rho_{\rm ref}\,\nabla\!\left(\dfrac{q'_{\mathrm{ivar}}}{\rho_{\rm ref}}\right),
      & \mathrm{ivar}\in\{\rho,\rho u,\rho v,\rho w\},\\[2ex]
    \mu|_e\,\rho_{\rm ref}\,\nabla\!\left(\dfrac{E'_{\rm nt}}{\rho_{\rm ref}}\right)
    + \mu^{\rm th}|_e\,\rho_{\rm ref}\,\nabla\!\left(\dfrac{E'_{\rm th}}{\rho_{\rm ref}}\right),
      & \mathrm{ivar}=E,\\[2ex]
    \mu|_e\,\nabla\!\left(q'_{\mathrm{ivar}}\right),
      & \mathrm{ivar}\in\{B_x,B_y,B_z,\psi\},
  \end{cases}
  \label{eq:fe_dissipation}
\end{equation}
where $(\cdot)'=(\cdot)-(\cdot)_{\rm ref}$, and $E_{\rm th}=p/(\gamma-1)$ and $E_{\rm nt}=E-E_{\rm th}$ are, respectively, the thermal and non-thermal parts of the total energy. The thermal viscous coefficient above is 
\begin{equation}
  \mu^{\rm th}|_e=\max\!\left(\frac{\gamma(\gamma-1)}{\mathrm{Pr}}\,\mu^{\rm res}|_e,\;
  C_{\min}\,\Delta_e\lambda_e\right),\qquad \mathrm{Pr}=1 ,
\end{equation}
with $\mu^{\rm res}|_e$ the residual-based part of $\mu|_e$ in Eq.~\eqref{eq:mu}, before the $C_{\min}$ floor is applied.
The value of $c_h$ is computed once in the initial state and stored. This is a slight simplification compared to Son et al.'s paper where $c_h$ is calculated at every time step, but no meaningful differences with their results can be observed.

\begin{table*}[htbp]
  \caption{Flux emergence: normalization units (in the cgs unit system) of the physical quantities. Here $k_{\mathrm{B}}$ and $m$ denote the Boltzmann constant ($1.380649\times 10^{-16}$ erg/K in cgs, or $1.380649\times 10^{-23}$ J/K in SI units) and the mean particle mass, respectively. Magnetic fields are in Heaviside--Lorentz units, $B_0=\sqrt{\rho_0 c_0^2}$; the corresponding field in gauss is $B_{\rm G}=\sqrt{4\pi}\,B_0\,\tilde{B}$, where $\tilde{B}$ is the non-dimensional field. $p(0)=p_0/\gamma$.
  Adapted from \cite{son2025comparative}.}
  \label{tab:Sun-units}
  \renewcommand{\arraystretch}{1.6}
  \begin{ruledtabular}
  \begin{tabular}{lccc}
    Quantity & Symbol & Definition & Units \\
    \colrule
    Pressure scale height & $H_0$    & $k_{\mathrm{B}}T_0/(m g_0)$ & [cm] \\
    Time                  & $\tau_0$ & $H_0/c_0$                                     & [s] \\
    Velocity              & $c_0$    & $\left(\dfrac{\gamma k_{\mathrm{B}}T_0}{m}\right)^{1/2}$ & [cm\,s$^{-1}$] \\
    Density               & $\rho_0$ & $-$                                               & [g\,cm$^{-3}$] \\
    Pressure              & $p_0$    & $\rho_0 c_0^2$                                         & [dyne\,cm$^{-2}$] \\
    Temperature           & $T_0$    & $-$         & [K] \\
    Magnetic field        & $B_0$    & $\left(\rho_0 c_0^2\right)^{1/2}$                      & [G$/\sqrt{4\pi}$] \\
    Gravitational acceleration & $g_0$    & $-$  & [cm\,s$^{-2}$]\\
  \end{tabular}
  \end{ruledtabular}
\end{table*}
A thorough analysis of the effect of \dsgs on the flux emergence dynamics in two and three dimensions is on-going work whose results are being compared to the dynamics simulated in \cite{leake2010tests, leake2014simulations, leake2022role}.

\begin{figure}[htbp]
  \centering
    \includegraphics[width=0.49\textwidth]{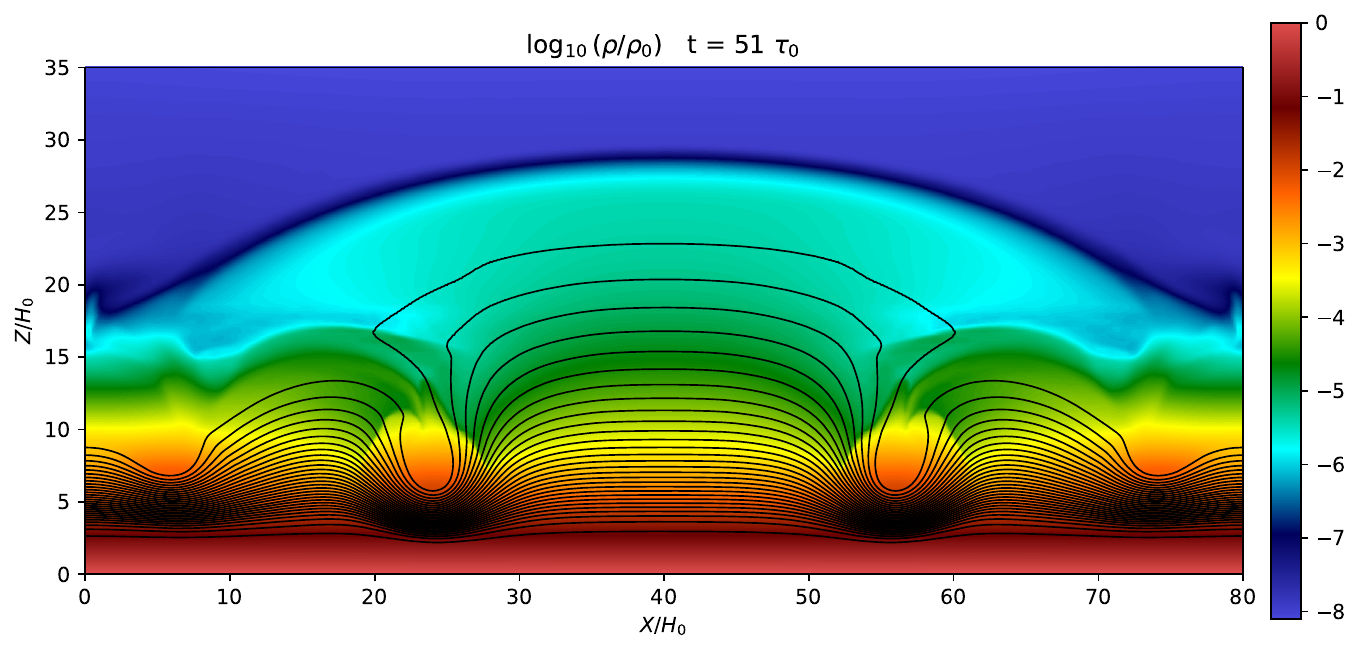}
    \includegraphics[width=0.49\textwidth]{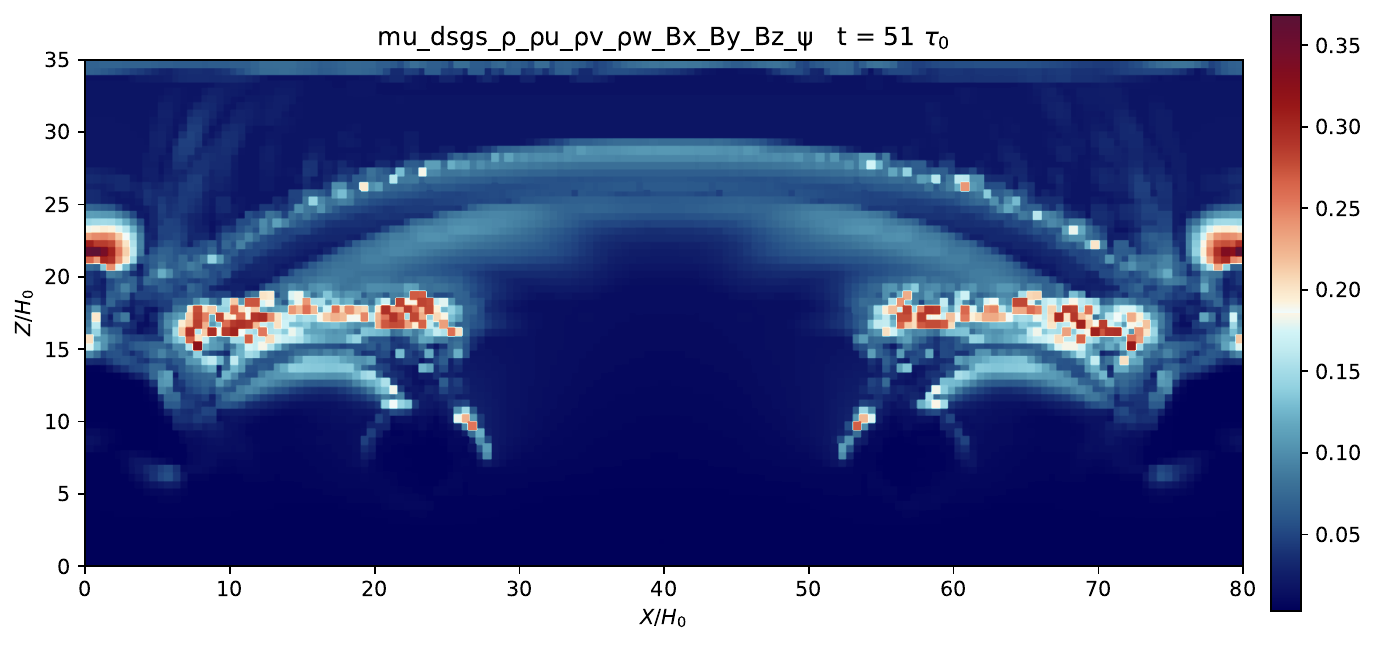}
    \caption{Flux emergence in solar atmosphere. Left: magnetic field (black iso-contours), velocity vectors, and density distribution in $\log_{10}$ scale (color) at $t = 51\tau_0$. Right: \dsgs coefficient $\mu|_e$ of Eq.~\eqref{eq:fe_dissipation} at the same time. Simulation using $160\times 70$ $4^{th}$-order spectral elements, or $640\times 280$ points.}
  \label{fig:FluxEmergence}
\end{figure}
Because an exact solution to this problem does not exist, a direct quantitative and qualitative comparison against the literature is necessary. The results in Fig.~\ref{fig:FluxEmergence} are in qualitative agreement with the WENO solutions of Son et al. \cite{son2025comparative}, computed on $2400^2$ grids, whereas ours uses $640\times 280$ points.
The structure of the shock capturing coefficient (right panel) properly identifies the same shock positions reported in Fig.3-a of \cite{son2025comparative}.

% % \begin{figure}
% %     \centering
% %     \includegraphics[width=\linewidth]{figures/flux_emergence_Leake2010_density-1955-2185.png}
% %     \caption{Log of density and field lines for the low tension tube of \cite[Fig.3-erratum]{leake2010tests}. The arrows indicate the direction of $B_x$ in the $x-y$ plane.}
% %     \label{fig:SunLeake2010rho}
% % \end{figure}

% \begin{figure}
%     \centering
%     \includegraphics[width=\linewidth]{figures/flux_emergence_Leake2010_mu_dsgs_momentum-1955-2185.png}
%     \caption{Like Fig.~\ref{fig:SunLeake2010rho}, but for the $mu$ coefficient. It is plotted in log scale to capture the very small values above the dome.}
%     \label{fig:SunLeake2010mu}
% \end{figure}

\section{Remark on positivity preservation}
The tensor-product SEM implementation with inexact integration yields a diagonal mass matrix. While the quadrature error is kept small for polynomial orders 4 and above \cite{giraldoBOOK}, the diagonal mass matrix may cause trouble with respect to stability preservation (see \cite{dao2022high, guermondPopov2014, marrasEtAl2012a, marrasPHD} and citations therein). Positivity holds for the regularized equations if $\nabla\cdot \BB=0$ exactly \cite[Thm. 3.1, Rem. 3.3]{dao2022monolithic}; that is why the limiter is necessary for some of the cases presented above.

\section{Summary}
\label{sec:summary}
We presented a residual-based shock capturing model, DynSGS, for the continuous spectral element (CGSEM) solution of the ideal GLM-MGD equations in 2.5 dimensions. The viscosity coefficient of the model is a function of the residual of the inviscid equations and is calculated element-by-element. 
Its magnitude is capped from above by the first-order 
$C_2\Delta_e\lambda_e$ and, where needed, from below by
$C_{\min}\Delta_e\lambda_e$, where $\lambda_e$ is the maximum characteristic wave speed in the element. Following the monolithic parabolic regularization of Guermond and Popov~\cite{guermondPopov2014} and Dao and Nazarov~\cite{dao2022monolithic}, the same coefficient diffuses every conserved variable, including density and the magnetic field, but does not affect the conservation properties of the numerical solution. The model only requires the residual of the governing equations and the local maximum wave speed; it does not depend on the details of the spatial discretization and can be added to other numerical methods with little effort. Every step detailed in Algorithm~\ref{alg:dsgs} is a one-to-one map of the implementation in Jexpresso.jl.

The model was tested on a suite of standard MGD benchmarks of increasing difficulty:
\begin{itemize}
\item For the smooth circularly polarized Alfv\'en wave, the residual stays below the cutoff $c$ (Table~\ref{tab:dsgs_sigma_c}) where the wave is resolved, so that $\mu|_e$ vanishes and the stabilized solution coincides with the inviscid one (i.e. Galerkin) for polynomial orders 3 to 7.
\item In the Brio--Wu shock tube, solved with orders 4 to 7 at approximately the same effective resolution (i.e. the number of elements is decreased as the order is increased), the solution agrees with the HLL reference; the level of oscillation near the shocks is controlled by $C_{\min}$, with smoother solutions for larger $C_{\min}$, without majorly affecting the shock position and sharpness.
\item In the Orszag--Tang vortex, the \dsgs coefficient is localized at the shocks and the finest filaments are captured on grids of up to $4096^2$ points. The pressure field cuts at all SEM resolutions agree closely with the Athena $1024^2$ solution.
\item The rotor, the blast and the dense-cloud--magnetosonic-shock interaction are captured with sharp and well-localized dissipation in agreement with the literature. %To preserve positive pressure and density, these problems required the use of a limiter. The Zhang-Shu limiter was successfully used for this purpose although the original version was designed for DGSEM.
\item The Mach 800 astrophysical jet (fast Mach number 66.7) reaches $y\approx 1.3$ at $t=0.002$ and reproduces the structures reported by Wu and Shu~\cite{wu2018provably}.
\item In the two-dimensional flux emergence problem of Son et
al.~\cite{son2025comparative}, the dissipation acts on the departure from the stratified magnetostatic state, and the solution at $t=51\tau_0$ is in qualitative agreement with their WENO solutions. Our grid has $640\times 280$ points against Son et al.'s $2400^2$.
\end{itemize}
All two-dimensional shock problems were run with elements of order 4.

DynSGS alone does not guarantee positivity, because a residual-based viscosity does not satisfy a maximum principle and the CGSEM mass matrix is diagonal by construction since inexact quadrature is used in the code SEM (for orders greater than 2 only). For the rotor, the blast, the shock--cloud interaction and the jet, we therefore combine DynSGS with a continuous Galerkin version of the Zhang-Shu's positivity limiter~\cite{zhang2010positivity}. Notice that the shock capturing model and the limiter are complementary and not alternatives (Table~\ref{tab:dsgs-vs-limiter}). The limiter acts on the undershoots within one Runge-Kutta stage but does not have a stabilizing effect, whereas DynSGS, which requires one or more time steps to be fully effective, has a dissipative effect which leads to numerical stability and its residual-based nature is what leads to the shock capturing capability. 
The limiter acts when a quantity of interest (pressure, for example) becomes negative and is either on or off along the simulation. DynSGS, on the other hand, acts on the presence of gradients in the solution regardless of the value of the oscillation (negative or not).
The blast is the clearest example: the limiter is active only in the first step, and the energy stays constant afterwards. The Alfv\'en, Brio--Wu, Orszag--Tang and flux emergence problems run without the limiter.

\section{AI assistance}
\label{sec:AIusage}
The author has been the lead architect and co-developer of Jexpresso.jl since the summer of 2021 and a first paper using Jexpresso.jl was written in 2024 by Yassine Tissaoui, James Kelly and SM \cite{tissaoui2025efficient} without AI contributions. 
The author started to use Anthropic's Claude Code in spring 2026 to help with debugging tasks.
At the time of writing this paper, Claude Code was used beyond debugging in the following ways:
To add the initial conditions and fill in the flux and source arrays of each test case; To implement the Zhang and Shu's positivity limiter required by some of the tests, as well as a characteristic-based far-field condition for the open boundaries of the shock--cloud problem in \S~\ref{sec:cloud-shock}. To build the HLL reference solution to the 1D Brio and Wu's shock problem from \S~\ref{sec:brioWu}.
It was furthermore used to write the post-processing scripts and create all of the plots presented in the paper. While all of the above was done under the author's direct supervision and instructions, Claude independently spotted and fixed bugs that were not visible by looking at the results; one of them was a mismatch of node positions across the periodic seams of the meshes that caused spurious conservation errors but not contour irregularities clearly evident to the eye.
The continuous Galerkin numerical backbone of Jexpresso.jl, including \dsgs was not modified by Claude.

Before running the production tests on the NJIT's HPC cluster, Claude Code did what the author would historically do by hand: it ran convergence and parameter tests to inform the stabilization settings required by each case (e.g. DynSGS sensor types, positivity thresholds, etc.).

AI was used to check typos and inconsistencies throughout the text in terms of definitions and constants; it was also used to write Algorithms~\ref{alg:dsgs} and \ref{alg:positivity}.

\section{Code and data availability}
The results presented in this paper were obtained with the open-source, multi-physics, parallel software Jexpresso.jl \cite{jexpresso}. The specific branch and revision version is available on \url{https://doi.org/10.5281/zenodo.25419870}. The same version is also available as a Jexpresso pre-release MHDPaper-v1.0 at \url{https://github.com/smarras79/Jexpresso/releases/tag/MHDpaper}.
For quick testing without requiring a large HPC system, a coarse setup of the paper's problem is provided in the directory {\tt Jexpresso/problems/MHDcoarse} whereas the operational high-resolution setups of the paper are in  {\tt Jexpresso/problems/MHD}.

The code and the paper use the same notation except for $C_2$ used in the paper which translates into $C_{\rm max}$ in the code (\texttt{:dsgs\_Cmax}), and the positions of $E$ and $\rho w$ in the code's solution vector (and everything tied to them) are reversed in the paper.

\section{Acknowledgments}
The author is grateful for the discussions with Dr. Ond\v{r}ej Pejcha and Dr. V\'aclav Ku\v{c}era who inspired this work during his sabbatical leave at Charles University in Prague. While in Prague, SM was generously hosted by Dr. Erin Carson in the Department of Numerical Mathematics during fall and winter 2025. He is moreover grateful for the hospitality of Dr. Guillaume Houzeaux at the Barcelona Supercomputing Center during Summer 2026. The year-long sabbatical leave was supported by NJIT's sabbatical program; this support is greatly appreciated. Finally, this work would have not been possible without the work of Yassine Tissaoui, Hang Wang, and the growing team of co-developers of Jexpresso.jl.

\section{Appendix A}
\paragraph{Post-processing of the magnetic field lines}
The magnetic field isolines in the left panel of Fig.~\ref{fig:FluxEmergence} are calculated as described below. 
In the $x$--$y$ plane the field lines are the isolines of the flux function
$A(x,y)$, defined by
\begin{equation}
  B_x = \frac{\partial A}{\partial y}, \qquad
  B_y = -\frac{\partial A}{\partial x},
  \qquad\text{i.e.}\quad
  \mathbf{B}_\perp = \nabla A\times \hat{\mathbf{z}},
  \label{eq:fluxfunction}
\end{equation}
so that $\mathbf{B}\cdot\nabla A = 0$: $A$ is constant along every field line
($A=A_z$, with $A_z$ the out-of-plane component of the vector potential).
Integrating along the lower boundary and then along each vertical line gives
\begin{equation}
  A(x,y) = -\int_{x_{\min}}^{x} B_y(x',y_{\min})\,\mathrm{d}x'
           + \int_{y_{\min}}^{y} B_x(x,y')\,\mathrm{d}y' ,
  \label{eq:Aintegral}
\end{equation}
which is path independent when $\nabla\cdot\mathbf{B}=0$.

Inside ParaView \cite{paraviewWeb}, $B_x$ and $B_y$ are first sampled on a uniform
$N_x\times N_y = 400\times 175$ grid. Each grid-point value is taken from the nearest LGL node of the spectral-element
solution. Equation~\eqref{eq:Aintegral} is then evaluated with the trapezoidal rule:
\begin{align}
  A_{1,1} &= 0, \nonumber\\
  A_{i,1} &= A_{i-1,1} - \tfrac12\left(B_{y;i,1}+B_{y;i-1,1}\right)\Delta x,
           & i &= 2,\dots,N_x, \\
  A_{i,j} &= A_{i,j-1} + \tfrac12\left(B_{x;i,j}+B_{x;i,j-1}\right)\Delta y,
           & j &= 2,\dots,N_y .
\end{align}
The plotted field lines are the $N_\ell = 29$ isolines
\begin{equation}
  A = A_k \equiv A_{\min} + \frac{k}{N_\ell+1}\,\bigl(A_{\max}-A_{\min}\bigr),
  \qquad k = 1,\dots,N_\ell ,
  \label{eq:Alevels}
\end{equation}
where $A_{\min}$ and $A_{\max}$ are the linear extrema  of $A$ (as opposed to the $\log_{10}$ $\rho$ values) at a given time level.

The levels are equally spaced in $A$, so each pair of neighbouring lines
encloses the same magnetic flux per unit length in $z$,
$\Delta\Phi = (A_{\max}-A_{\min})/(N_\ell+1)$.